\documentclass{article}

\usepackage[a4paper, portrait, margin=1in]{geometry}
\usepackage{graphicx} % Required for inserting images
\usepackage[english]{babel}
\usepackage[utf8x]{inputenc}
\usepackage[colorinlistoftodos]{todonotes} % MST - package for todo notes
\usepackage{float}
\usepackage{multirow}
\usepackage[colorlinks, citecolor=cyan]{hyperref}
\usepackage{verbatim}
\usepackage[table]{xcolor}
\usepackage{amsmath}
\AtBeginEnvironment{gather}{
\setlength{\abovedisplayskip}{0pt}
}
\usepackage{adjustbox}
\usepackage[backend=biber,sorting=none, minbibnames=3, style=numeric-comp]{biblatex}
\usepackage{amsmath}

\usepackage{lineno}
\usepackage{wrapfig}

\usepackage[font=footnotesize]{caption}
\usepackage{subcaption}
\usepackage{titlesec}
\titlespacing\section{0pt}{12pt plus 4pt minus 2pt}{0pt plus 2pt minus 2pt}
\titlespacing\subsection{12pt}{12pt plus 4pt minus 2pt}{0pt plus 2pt minus 2pt}
\titlespacing\subsubsection{12pt}{12pt plus 4pt minus 2pt}{0pt plus 2pt minus 2pt}
\titleformat{\section}{\normalfont\fontsize{12}{15}\bfseries}{\thesection.}{1em}{}
\titleformat{\subsection}{\normalfont\fontsize{12}{15}\bfseries}{\thesubsection.}{1em}{}
\titleformat{\subsubsection}{\normalfont\fontsize{12}{15}\bfseries}{\thesubsubsection.}{1em}{}
\usepackage{enumitem}

\title{\textbf{\huge Single-Shot Iterative Recovery of Attenuation and Dark-field using Modulated Phase Grating: a stepping-free approach}}

\usepackage{authblk}

\author[1]{Murtuza S. Taqi}
\author[2]{Hunter C. Meyer}
\author[1*]{Joyoni Dey}
\affil[1]{Department of Physics and Astronomy, Louisiana State University, Baton Rouge, LA, 70803}
\affil[2]{University of Colorado Anschutz, School of Medicine, Aurora, CO, 80045}

\affil[*]{Corresponding Author: deyj@lsu.edu}

\date{} % Need to do this or else the date is shown

\begin{document}

\maketitle

\begin{abstract}

X-ray interferometry is an emerging diagnostic technology enabling small-angle scatter (dark-field) contrast in addition to x-ray attenuation. Dark-field has demonstrated potential for lung, breast and bone imaging. Conventional phase-stepping (PS) requires multiple exposures with precise grating translation, increasing acquisition time and sensitivity to motion. Single-shot acquisition eliminates stepping, potentially improving dose efficiency and enabling faster computed tomography (CT). We demonstrate single-shot iterative recovery (SS-IR) of attenuation and dark-field signals using an analyzer-less modulated phase grating (MPG) interferometer. As single-shot recovery is ill-posed, attenuation is recovered first using model-based iterative recovery with first-harmonic suppression and spatial regularization. Dark-field is then estimated using regularized coarse-to-fine iterative recovery. SS-IR was compared with single-shot Fourier-transform (SS-FT) recovery and PS for radiography and with PS for CT. SS-IR produced attenuation and dark-field images comparable to PS. In a porous material, the dark-field contrast-to-noise ratio (CNR) was 6.23 for SS-IR with a 15 s exposure versus 4.94 for PS (5 steps of 5 s each). Thus, the CNR was 26\% higher with 40\% less exposure time. SS-FT yielded severe dark-field recovery artifacts at the edges. SS-IR was applied to all 230 projections, and the reconstructed attenuation and dark-field CT volumes showed similar structural features to PS, demonstrating SS-IR feasibility for CT. These findings demonstrate iterative signal recovery from directly resolvable MPG fringes without multiple phase-stepped exposures. The proposed approach has the potential to simplify x-ray interferometry acquisition, improve dose efficiency, and facilitate clinical applications requiring shorter acquisition times.

\end{abstract}

\section{Introduction}
\label{sec:introduction}

X-ray grating interferometry (XGI) enables the simultaneous acquisition of three complementary imaging signals: attenuation, differential-phase, and dark-field contrast. While attenuation provides information about x-ray absorption, differential phase contrast is sensitive to refraction, and dark-field contrast provides information about ultra-small-angle x-ray scattering arising from unresolved microstructures. Among the various phase-contrast imaging techniques, XGI has demonstrated considerable potential for clinical translation. Its applications have been investigated in lung imaging, joint imaging, and kidney stone characterization \cite{bib:Scherer2015kidney, bib:yoshioka2020cartilage}.  In particular, dark-field imaging has shown significant promise for lung imaging because of its sensitivity to the numerous air–tissue interfaces within the pulmonary alveoli. Clinical investigations have demonstrated its potential for detecting structural changes associated with emphysema and COVID-19-associated pneumonia, while other studies have investigated its application to pulmonary fibrosis and chronic obstructive pulmonary disease (COPD) \cite{bib:Urban2024DF_correction, bib:willer2021Clinical_DF}. Although XGI also provides differential phase-contrast information, clinical applications have primarily emphasized the complementary attenuation and dark-field signals and they will be the primary focus for this work.

\begin{figure}[htbp]
    
    \centering
    \begin{minipage}{0.44\linewidth}
        \centering
        \includegraphics[width=\linewidth]{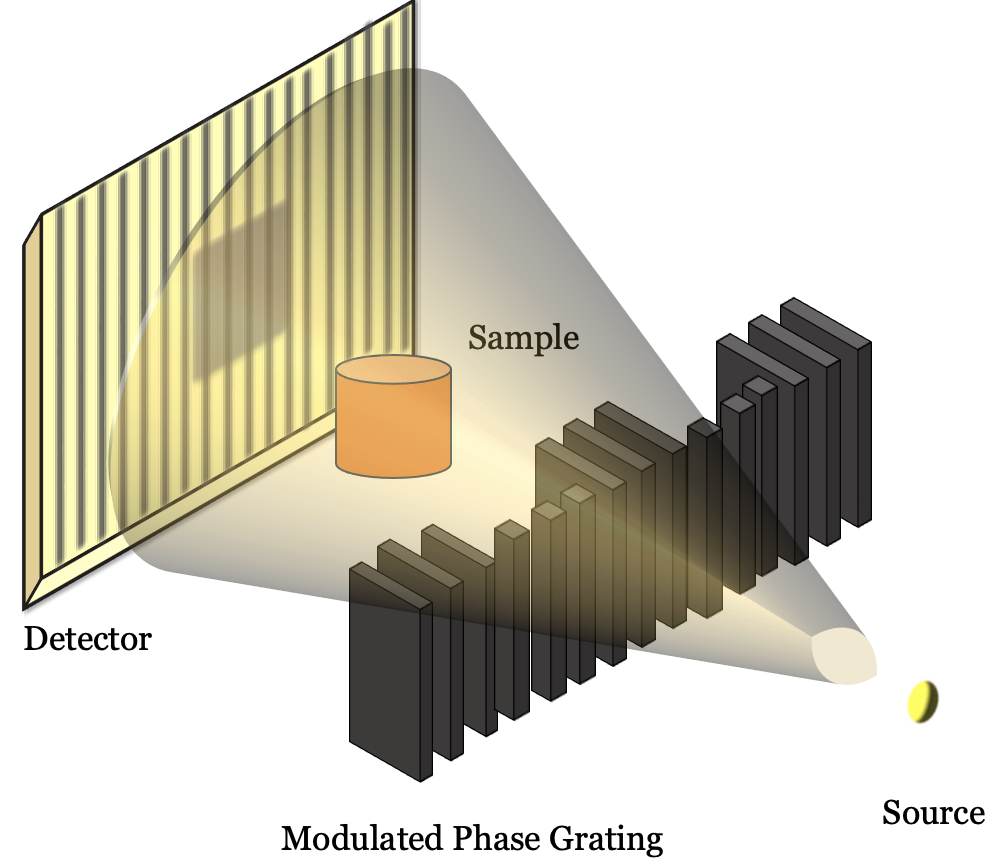}
        \caption{Schematic of the Modulated Phase Grating with a single phase grating (Not to scale). }
        \label{fig:MPG schematic}
        
    \end{minipage}
    \hfill
    \begin{minipage}{0.50\linewidth}
        \centering
        \includegraphics[width=\linewidth]{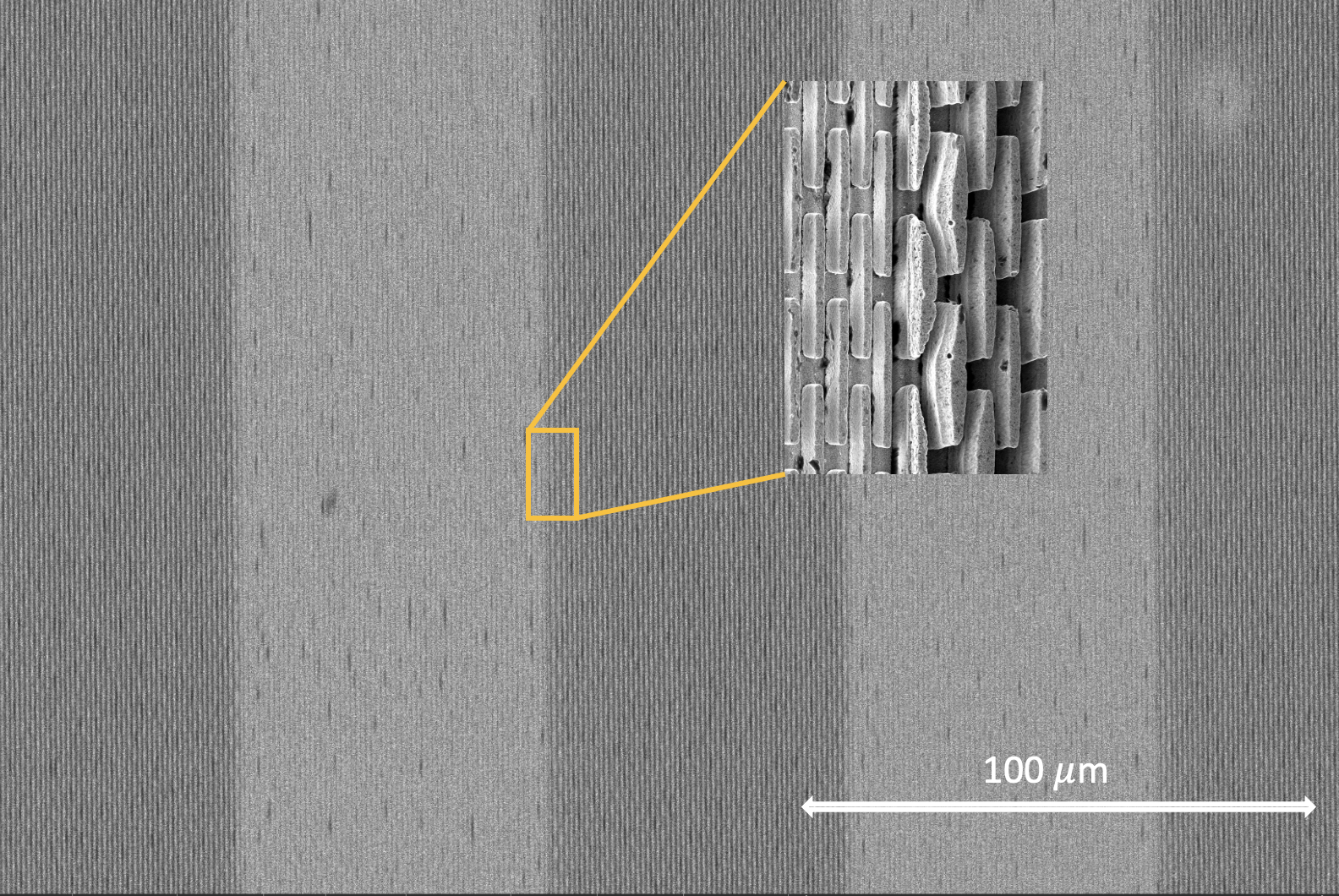}
        \caption{SEM image of the MPG (pictured flat at 0 $^\circ$). The inset (tilted 40 $^\circ$) shows the zoomed boundary of the MPG highlighting the difference between the bars height.}
        \label{fig:MPG SEM}
    \end{minipage}

\end{figure}

XGI has been demonstrated using several interferometric configurations, including Talbot interferometry, Talbot--Lau interferometry (TLI), and dual-phase-grating interferometry. Among these, TLI is one of the most established configurations and typically employs three gratings: a source grating ($G_0$), a phase grating ($G_1$), and an analyzer grating ($G_2$). The $G_1$ grating generates the fringe pattern.  Disturbances in the fringe pattern generate the three imaging signals. The source grating relaxes the spatial coherence requirements, enabling the use of conventional x-ray sources. The resulting fringes are generally too fine to be directly resolved by conventional clinical detectors, requiring the analyzer grating for signal retrieval. However, the analyzer grating absorbs a substantial fraction of the incident photons, reducing dose efficiency. Bertilson \textit{et al.} demonstrated through simulations that removing the analyzer grating could achieve comparable image contrast-to-noise ratio at a fivefold lower dose under the investigated conditions \cite{bib:BertilsonPMB2024}. Moreover, having an additional grating complicates grating alignment and require  manufacturing a large $G_2$ grating to cover a large area \cite{bib:Frank2022COVID_darfield}. Analyzer-less solutions have been proposed but remain challenging to implement with a clinical detector and require high-resolution detectors \cite{bib:BertilsonPMB2024, bib:cartier2016micrometer}. Analyzer-less systems with clinical detectors exist such as dual-phase-grating interferometry \cite{bib:Miao2015NanometricGratings, bib:Spindler2025DPG} and, from our group, using a Modulated Phase Grating (MPG) \cite{bib:HidrovoMeyerRSI, bib:MeyerDeySciRep2024, bib:Meyer2026moire}. MPG is a promising approach which generates interference fringes that can be directly resolved by the detector without an analyzer grating and makes it suitable for larger-field-of-view imaging. A schematic for the MPG setup is shown in Fig. \ref{fig:MPG schematic} and an SEM is shown in Fig. \ref{fig:MPG SEM}. The ability to generate directly resolvable fringes without an analyzer grating makes MPG a promising platform for developing single-shot imaging techniques.

Conventionally, attenuation, differential phase-contrast, and dark-field signals are recovered using phase stepping (PS), in which one of the gratings is translated through a series of discrete positions, with an exposure acquired at each position. At least three phase steps are required to recover the mean intensity, fringe amplitude, and phase of a sinusoidal stepping curve. These translations require precise mechanical positioning, which can introduce instabilities and increase acquisition time and sensitivity to sample motion. Alternatively, single-shot acquisition using Fourier-transform (FT) analysis enables retrieval of the imaging signals from a single exposure by separating the spatial harmonics of the interference pattern \cite{bib:HaroldWen2010singleshot}. However, frequency-domain filtering may introduce spatial-resolution limitations and reconstruction artifacts, particularly near sharp object boundaries.

Several approaches have been investigated to reduce or eliminate the need for conventional phase stepping. Bevins \textit{et al.} demonstrated single-shot multicontrast CT using Fourier analysis of a Moir\'e pattern generated by a slight relative rotation of the phase and analyzer gratings in a Talbot--Lau interferometer \cite{bib:Bevins}. Zanette \textit{et al.} introduced sliding-window acquisition schemes that reduce the number of required exposures per projection angle by combining interferograms acquired at different angular and grating positions \cite{bib:Zanette2012trimodal}. Although this approach reduces acquisition time, one grating translation is still required between projections. Kottler \textit{et al.} proposed a scanning approach using staggered line detectors to acquire phase-stepping information without conventional grating translation, but requiring relative scanning motion between the object and detector system \cite{bib:kottler2007FringeScanning}. Teuffenbach \textit{et al.} subsequently combined an existing interferogram-based statistical iterative reconstruction (IBSIR) algorithm with sliding-window and electromagnetic focal-spot phase-stepping acquisition schemes, enabling tomographic reconstruction with one exposure per projection angle \cite{bib:teuffenbach2017grating}. However, these acquisition schemes still require changes in the grating or focal-spot position between projections, and the iterative reconstruction uses interferograms acquired across multiple projection angles.

Other stepping-free approaches have employed modified analyzer-grating designs to encode different fringe positions across neighboring detector pixels. Ge \textit{et al.} demonstrated differential phase-contrast recovery using a staggered analyzer grating \cite{bib:Ge2014Modified_grating}, while Fu \textit{et al.} extended this approach to the retrieval of attenuation, differential phase contrast, and dark-field signals from a single exposure \cite{bib:Jian_fu_Steppingfree}. However, combining neighboring detector pixels to estimate the phase-stepping signal introduces spatial-resolution limitations, requires high-resolution detectors not suitable for the clinic and can produce artifacts near sharp object boundaries.

In this work, we propose a single-shot iterative recovery (SS-IR) method for retrieving attenuation and dark-field signals from an analyzer-less MPG interferometer without mechanical or electromagnetic phase-stepping. Unlike conventional Fourier-based single-shot retrieval, the proposed method employs a physical forward model of the reference and object intensities and recovers the imaging parameters through sequential regularized optimization. The method operates independently on each object projection without requiring additional phase-shifted measurements or information from neighboring projection angles. The performance of SS-IR is evaluated against conventional single-shot Fourier-transform (SS-FT) recovery and phase-stepping (PS) measurements. Experimental validation is performed using radiographic and computed tomography (CT) acquisitions with a polychromatic microfocus x-ray source and an indirect detector with a pixel size of $75~\mu\mathrm{m}$.

\section{Methods}
\label{sec:Methods}

\subsection{Projection Recovery for Single-Shot}

For single-shot recovery, we have only a reference image (grating only) and one object image (grating and object) for a radiograph. In this section, we describe a method to recover the object parameters, namely the attenuation and dark-field projection images. After projection recovery, we applied standard CT reconstruction.

The reference intensity equation was modeled as follows:
\begin{equation}
\label{eq:reference_signal}
I_{\mathrm{ref}}(x,y) = B  + A \cos\left(\frac{2\pi}{P_d}(x+t_0)\right)
\end{equation}

where \textit{A(x,y)} is the amplitude, \textit{B(x,y)} is the bias, \textit{$P_d$} is the fringe period on the detector and $\frac{2\pi}{P_{d}} t_0(x,y)$ is the initial grating phase. 

The equation used for modeling the object intensity image was as follows:
\begin{equation}
I_{\mathrm{obj}}(x,y) =  e^{-\mu T} \left[B + A e^{-S}
\cos\left(\frac{2\pi}{P_d}(x+t_0+t_{\mathrm{ph}})\right)\right]
\label{eq:object_modeling}
\end{equation}

here $\mu T(x,y)$,  $t_{\mathrm{ph}}(x,y)$, and $S(x,y)=\mu_d T(x,y)$ are the object parameters: attenuation, phase  and dark-field, each being 2D functions of $(x,y)$. The $ \mu T$  and $\mu_d T(x,y)$ are functional notations chosen to denote the total attenuation and total small-angle-scatter, which includes the corresponding coefficients as well as the thickness through the material.  %  \todo[inline]{write S= epsilon T, and mu is linear attenuation, T is thickness, }
 
The projection images were recovered in two stages. The first stage recovers the parameters of the reference image, and the second stage recovers the object parameters from the object image.

\subsubsection{Stage 1: Recovery of Reference parameters}
The reference parameters $A$, $B$ and $t_0$ were initially estimated using two-dimensional Gaussian-windowed quadrature demodulation, based on the spatially localized Fourier analysis framework described by Qian \cite{bib:Qian20072D_QuadratureDemod}. 
 A Gaussian window with a radius of 20 pixels and a standard deviation of 4 pixels was used.

These estimates were subsequently used as initial guesses for iterative refinement of the reference parameters using Eq. \ref{eq:reference_signal}. 
The loss function was the sum-squared-error between measured  reference image $I^{\mathrm{meas}}_{\mathrm{ref}}$ (an example is given in the Results section, Figure \ref{fig:reference_line}) and the model, $I_{\mathrm{ref}}$ : \begin{equation}
\label{eq:loss fn reference}
\mathcal{L}(A,B,t_0)=\sum_{x,y}\left[I^{\mathrm{meas}}_{\mathrm{ref}}(x,y)-I_{\mathrm{ref}}(x,y;A,B,t_0)\right]^2 
\end{equation}
For the parameter recovery: \begin{equation}
(\hat{A},\hat{B},\hat{t}_0)=\underset{A,B,t_0}{\operatorname{arg\,min}}\;
\mathcal{L}(A,B,t_0)
\end{equation}

The reference parameters were iteratively refined in a sequential manner using the interior-point algorithm implemented in MATLAB's \textit{fmincon}. 

\subsubsection{Stage 2: Recovery of Object parameters}

Recovering attenuation and dark-field simultaneously from a single object exposure is an under-determined inverse problem, as two spatially varying object parameters must be estimated from a single measured intensity at each pixel. However, attenuation affects the overall signal intensity (both the zeroth and first harmonics of the measured intensity), whereas the dark-field affects only the first harmonic in the adopted model. This motivates a sequential recovery  in which attenuation is first recovered and then dark-field. We recover the attenuation using a first-harmonic suppression field and spatial regularization to minimize residual carrier leakage. Then keeping the recovered attenuation values fixed, the dark-field is estimated using a spatially regularized coarse-to-fine optimization. These constraints reduce the ambiguity between the two object parameters and stabilize the single-shot recovery.

%The phase is not typically not estimated in clinical cases and not used for clinical evaluation \cite{bib:Urban2024DF_correction}.
 
%The phase images in \cite{bib:MeyerDeySciRep2024,Meyer2025moire} fit noise.  Consequently, in the following discussion, differential phase contrast was not included as an independently recovered parameter.
For the cases considered here, object-induced fringe displacement (\(t_{\mathrm{ph}}\)) was small relative to measurement noise (Appendix \ref{appendix:Phase}) and we therefore set $t_{\mathrm{ph}}=0$ during optimization. %{\color{blue} For the MPGI setup, the phase sensitivity is quite low and thus the object induced fringe displacement was small relative to measurement noise.}

%%%%%%%%%%% 
% 
\begin{figure}[h]
    \centering

    % First image (top)
    \begin{subfigure}[t]{0.75\linewidth}
        \centering
        \includegraphics[width=\linewidth]{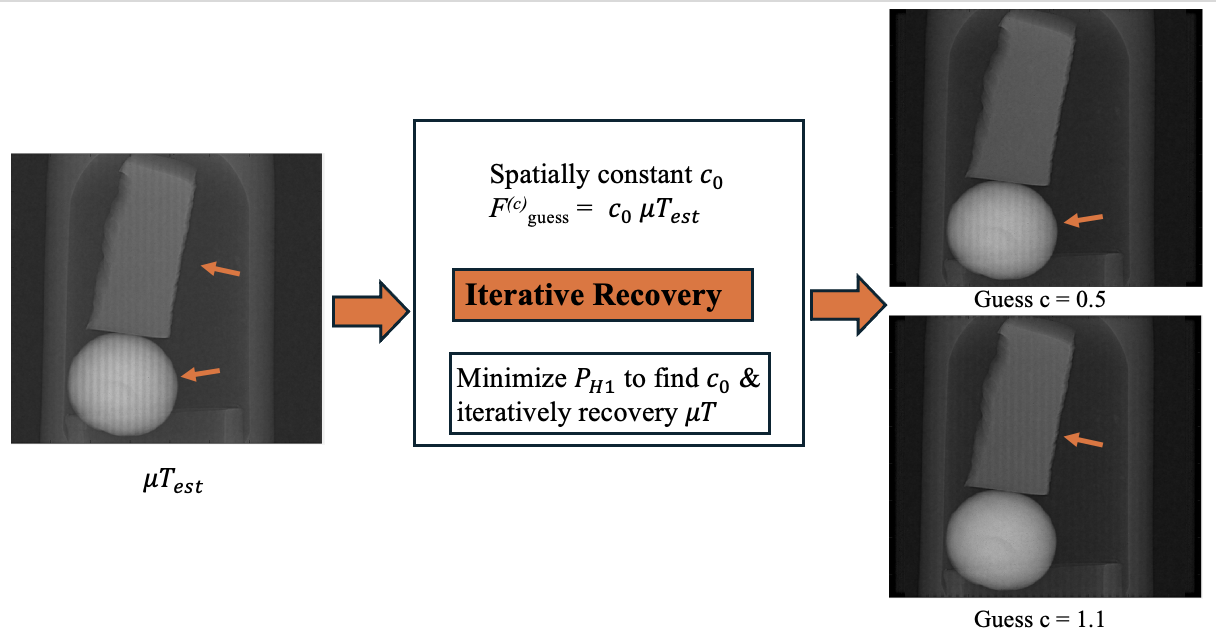}
        \caption{Conceptual illustration of attenuation recovery using a spatially constant $F_{\mathrm{guess}}^{(c)}$. Arrows indicate residual carrier leakage in different regions of the recovered image. The recovered attenuation is shown for demonstration only and was not used in the algorithm. }
        \label{fig:c-mask (a)}
    \end{subfigure}

    \vspace{0.3cm}

    % Second image (bottom)
    \begin{subfigure}[t]{0.75\linewidth}
        \centering
        \includegraphics[width=\linewidth]{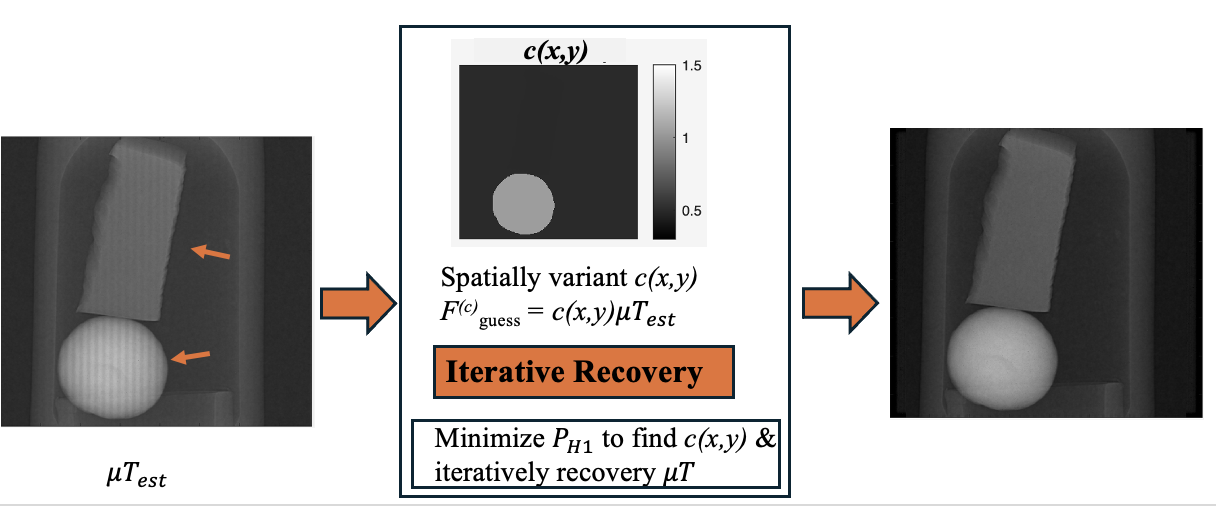}
        
        \caption{Attenuation recovery using a spatially variant $F_{\mathrm{guess}}^{(c)}$ and the recovered image has considerably reduced carrier leakage.}
        \label{fig:c_mask_b}
    \end{subfigure}

    \caption{Comparison of iterative attenuation recovery using a spatially constant coefficient $c_0$ and a spatially
    varying coefficient map $c(x,y)$ for constructing the
    auxiliary suppression field $F_{\mathrm{guess}}^{(c)}$.}
    \label{fig:C mask }
\end{figure}

\noindent\textbf{{Attenuation Recovery For Single-Shot Acquisition}}

Attenuation was recovered prior to dark-field using iterative optimization based on Eq.~\ref{eq:object_modeling}. Due to the ill-posed nature of the single-exposure recovery problem, direct iterative attenuation recovery can introduce stripe artifacts caused by residual first-harmonic carrier modulation. To overcome this problem, an auxiliary suppression field, $F_{\mathrm{guess}}$, was introduced into the object model as follows:

\begin{equation}
I_{\mathrm{obj}}(x,y) =
e^{-\mu T}
\left[
B + A e^{-F_{\mathrm{guess}}}
\cos\left(
\frac{2\pi}{P_d}(x+t_0)
\right)
\right]
\label{eq:object_modeling_F}
\end{equation}

Attenuation recovery with $F_{\mathrm{guess}}= Constant$  gives remnant stripe artifacts. We observed that the artifacts varied with different constant values, we therefore defined suppression field as $F_{\mathrm{guess}}^{(c)}(x,y)=c_0\,\mu T_{\mathrm{est}}(x,y)$ to help minimize the carrier leakage and reduce stripe artifacts. Here $c_0$ is a constant scalar and $\mu T_{\mathrm{est}}=-\ln\left(I^{\mathrm{meas}}_{\mathrm{obj}}/I^{\mathrm{meas}}_{\mathrm{ref}}\right)$ is shown in the left image on Figure \ref{fig:c-mask (a)}. Here $I^{\mathrm{meas}}_{\mathrm{obj}}$ is the measured object signal (an example given in Results section, Figure \ref{fig:object_line}.). An iterative minimization of the carrier leakage can be done by choosing a $c_0$ value that will result in an optimized recovery.  As illustrated in the Figure \ref{fig:c-mask (a)}, a given \(c_0\) may reduce residual carrier leakage in one region but leave stripe artifacts in another. Thus, a single coefficient may not adequately suppress carrier leakage throughout the image.
To overcome this limitation, a regionally varying coefficient map, $c(x,y)$, was introduced and the auxiliary suppression field was defined as $F_{\mathrm{guess}}^{(c)}(x,y) =c(x,y)\,\mu T_{\mathrm{est}}(x,y)$. The $c(x,y)$ is allowed to vary between auto-segmented regions. 
The initial attenuation image $\mu T_{\mathrm{est}}$ was automatically segmented using intensity thresholding and connected-component labeling. Each segmented region was denoted by $R_m$, where $m=1,2,\ldots,M$ and $M$ is the total number of
segmented regions. For each region $R_m$, the optimal coefficient
$\hat c_m$ was determined by minimizing the residual
first-harmonic carrier leakage,

\begin{equation}
\hat c_m =
\underset{c}{\operatorname{arg\,min}}
P_{H1}^{(m)}(c),
\label{eq:c_optimization}
\end{equation}

where $P_{H1}^{(m)}(c)$ represents the residual
first-harmonic score evaluated within region $R_m$. For each candidate coefficient $c$ over the search interval $c \in [0.2, 1.5]$ with step of 0.1, the slowly varying background of the recovered attenuation image was removed using a row-wise moving median filter (illustrated in Appendix \ref{Appendix B}). The residual
first-harmonic score was then calculated as

\begin{equation}
\label{eq:P_H1}
P_{H1}^{(m)}(c) =
\frac{
\sum_y N_{m,y}
\left(a_{1,y}^{2}+b_{1,y}^{2}\right)
}{
\sum_y N_{m,y}
}.
\end{equation}

Here, \(N_{m,y}\) is the number of pixels belonging to region \(R_m\) in row \(y\), \(a_{1,y}\) and \(b_{1,y}\) are the normalized cosine and sine projection coefficients of the residual obtained after removing slowly varying background. 

The optimized coefficients in each region formed a
piecewise-constant coefficient map $c(x,y)$, as illustrated in Fig. \ref{fig:c_mask_b}. This map was used to construct the final auxiliary
suppression field $F_{\mathrm{guess}}$.
The attenuation image was then iteratively
recovered (detailed below) using the spatially varying suppression
field, reducing residual carrier leakage robustly across the different regions shown in attenuation recovery in Fig. \ref{fig:c_mask_b}.

The attenuation (Fig. \ref{fig:c_mask_b}) was iteratively recovered using a relaxed Newton update derived from the Poisson negative log-likelihood with total-variation (TV) regularization. The regularized attenuation recovery was formulated as

\begin{equation}
\widehat{\mu T}^{(c)} =
\underset{\mu T}{\operatorname{arg\,min}}
\left[
\mathcal{L}_{\mathrm{Poisson}}
(\mu T;F_{\mathrm{guess}}^{(c)})
+
\lambda_{\mu T} R_{\mathrm{TV}}(\mu T)
\right]
\label{eq:muT_optimization}
\end{equation}

where the Poisson negative log-likelihood is defined as

\begin{equation}
\mathcal{L}_{\mathrm{Poisson}} =
\sum_{x,y}
\left[
I_{\mathrm{obj}}(x,y)
-
I^{meas}_{\mathrm{obj}}(x,y)
\ln I_{\mathrm{obj}}(x,y)
\right].
\label{eq:poisson_loss}
\end{equation}

Here, $\lambda_{\mu T}$ is the regularization weight, and $R_{\mathrm{TV}}$ is the total-variation regularizer, which suppresses noise while preserving image edges. The value of $\lambda_{\mu T}$ was set to $10^{-4}$ and kept fixed across all projection recoveries.

Though not the same, a conceptually related approach was demonstrated by Hahn \textit{et al.} \cite{bib:hahn2015statisticalCT}, who used absorption-derived masks to identify dense bone regions and modify statistical weighting in phase-contrast CT.   For objects with relatively uniform attenuation-to-dark-field relationships, a spatially constant coefficient $c_0$ may be sufficient. However, for objects containing materials
with disparate attenuation and scattering properties,
a spatially varying coefficient map $c(x,y)$ may be necessary to
effectively suppress residual carrier modulation. The recovered attenuation image was then fixed and used in the subsequent dark-field optimization as described next.

\noindent{\textbf{Dark-field Recovery for Single-Shot Acquisition}}

Following attenuation recovery, the attenuation was kept unchanged and the dark-field signal was recovered using a coarse-to-fine optimization. Dark-field recovery is sensitive to measurement noise because the dark-field parameter only modulates the fringe amplitude while attenuation influences the overall transmitted intensity.  In regions with weak fringe modulation the measured intensity provides limited information about the dark-field signal. Therefore, spatial regularization was introduced to stabilize the recovery.
 
 To improve numerical stability, the dark-field term was parameterized as $ q = e^{-S}$ in the object model in Eq. \ref{eq:object_modeling}. This makes the modeled intensity linear in $q$ for fixed attenuation and reference parameters. The parameter $q$ was recovered row-wise using a knot-based representation with linear interpolation. A coarse solution was first obtained using a relatively sparse knot spacing (9 pixels), and this solution was then used to initialize and constrain a finer-scale recovery (1 pixel). The optimization was performed using quasi-Newton implementation of $fminunc$ in MATLAB with a Huber data-fidelity term. The objective function can be written compactly as

\begin{equation}
\hat{\mathbf q}
=\underset{\mathbf q}{\operatorname{arg\,min}}
\left[
\mathcal{L}_{\mathrm{Huber}}
+
\lambda_q R_{\mathrm{smooth}}
+
\lambda_p R_{\mathrm{prior}}
\right]
\label{eq:S_optimization}
\end{equation}

where \(\mathcal{L}_{\mathrm{Huber}}\) penalizes the difference between the measured and modeled intensities, \( \lambda\) \ is the different weighing factor for each term, \(R_{\mathrm{smooth}}\) is a Huber-regularized second-difference penalty that suppresses rapid variations in \(q\), and \(R_{\mathrm{prior}}\) constrains the fine-scale solution toward the coarse estimate. The prior term is included only during the fine stage. The value used for $\lambda_q$ was $5 \times 10^{-3}$  and  $\lambda_p$  was $5 \times 10^{-4}$ and were kept fixed across all projections.

The Huber data-fidelity term penalizes the normalized residuals between the measured and modeled intensities, using the Huber function

\begin{equation}
\rho_\delta(r)=
\begin{cases}
\frac{1}{2}r^2, & |r|\leq\delta,\\
\delta\left(|r|-\frac{\delta}{2}\right),
& |r|>\delta,
\end{cases}
\label{eq:huber}
\end{equation}

where $r$ denotes the normalized intensity residual and $\delta$ is the Huber transition parameter and was set to 1.35. The regularization terms were defined as

\begin{equation}
\begin{aligned}
R_{\mathrm{smooth}}(\mathbf q)
&=\sum_{j=2}^{K-1}
\rho_\gamma(q_{j+1}-2q_j+q_{j-1}),\\
R_{\mathrm{prior}}(\mathbf q)
&=\frac{1}{2}\sum_{j=1}^{K}
(q_j-q_j^{\mathrm{coarse}})^2,
\end{aligned}
\label{eq:S_regularizers}
\end{equation}

\begin{wrapfigure}[10]{r}{0.4\textwidth}
    \centering
    \vspace{-10pt}
    \begin{subfigure}[t]{0.155\textwidth}
        \centering
        \includegraphics[width=\linewidth]{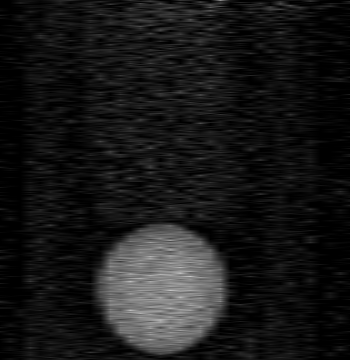}
        \caption{S coarse}
        \label{subfig:coarseS}
    \end{subfigure}\hspace{0.01\textwidth}%
    \begin{subfigure}[t]{0.155\textwidth}
        \centering
        \includegraphics[width=\linewidth]{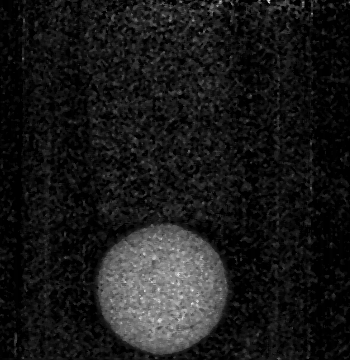}
        \caption{S fine.}
        \label{subfig:fineS}
    \end{subfigure}
    \caption{Coarse- and fine-scale dark-field ($S$) recovery
for the phantom at a different rotation angle. Display range: [0, 1.2].}
    \label{fig:coarse_fine_S}
    \vspace{-10pt}
\end{wrapfigure}

where $q_j$ represents the knot coefficients, $K$ is the number of knots, and
$q_j^{\mathrm{coarse}}$ is the coarse solution evaluated at the fine-scale knot positions. The parameter $\gamma$ controls the Huber transition for the second-difference regularizer and was set to 0.02 for coarse and $2 \times 10^{-4}$ for fine recovery. The smoothness term suppresses rapid variations in $q$, while the prior term constrains the fine-scale solution toward the coarse estimate. 

The coarse and fine $S$ recovery is shown in Fig. \ref{fig:coarse_fine_S} for comparison.

\noindent{\textbf{ Comparisons with Phase-stepping method and Fourier-based single-shot}}. 
In the Results section we compared the attenuation and dark-field methods described here (SS-IR) with phase-step acquisition followed by standard recovery \cite{bib:Marathe} and an existing Fourier-based single-shot method.

\subsection{Attenuation and Dark-field CT} 
%%%%%%%%%%%%%%%%

The CT data were collected using cone beam geometry with angles ranging from 0$^\circ$  to 229$^\circ$ with the sample rotated at 1$^\circ$. Single-shot acquisition took 15\,s  for each projection with the object. The reference image was acquired at every 60$^\circ$. The Phase Stepping acquisition took 5 phase steps with a grating step size of 24 $\mu$m, each phase step was 5\,s long. The geometry of the setup is stated in Table \ref{tab:experimental parameters}. 
After the projections were acquired, the attenuation and dark-field parameters were recovered for all the 230 angles using the single-shot (SS-IR) method and phase-stepping (PS) method. The reference parameters $A$, $B$, and $t_0$ were used for the following block of 60 projections as it showed minimal changes in reference between angles.
The CT sinograms were preprocessed using TomoPy \cite{bib:TOMOPY_Gursoy2014} to correct for bad detector pixels using built-in \textit{remove\_all\_stripe} 
method. After pre-processing, CT volumes were reconstructed for attenuation and dark-field using the SIRT (Simultaneous Iterative Reconstruction Technique) implementation in the ASTRA Toolbox \cite{bib:ASTRA_vanAarle2016}.

%%%%%%%%%%%%%%%%%%%
\subsection{Experimental setup}
\label{sec:Experimental}
\begin{table}[H]
\centering
\caption{Experimental parameters for MPG setup.}

\renewcommand{\arraystretch}{1.15}
\begin{tabular}{@{}l c r@{}}
\hline
Parameter & Symbol & Value \\
\hline
MPG duty cycle & $a_0$ & 0.5 \\
MPG Pitch & $p$ &  1~$\mu$m \\
MPG Fringe period &  $W$ & 120~$\mu$m \\
MPG Design Phase & $\phi$ & 3$\pi$/8 \\
Detector pixel size & &  75~$\mu$m  \\
Source-to-Detector distance & & 86.2 cm\\
Source-to-Grating distance & & 14.5 cm \\ 
Source-to-Object distance & & 28.5 cm\\
MPG material & & Gold \\
MPG design energy & & 25 $\text{keV}$ \\
\hline

\end{tabular}
\label{tab:experimental parameters}
\end{table}

The setup used a Hamamatsu L9181-02 microfocus x-ray source and Dexela 1512 x-ray detector with 75 $\mu$m × 75 $\mu$m pixels. Phase stepping was performed by stepping the MPG using a Newport VP-25XA motorized linear stage. The experiments were performed with 45 $\text{kVp}$ and 55 $\mu A$. More details about the MPG can be found here \cite{bib:MeyerDeySciRep2024}. The fringe period on the detector $P_d \approx 9.5$ pixels for the projections used.

Several sets of radiography and CT acquisitions were made, some taken on different days. 
On \textbf{Day A}, a radiographic phase-step (PS) acquisition had 5 steps of 15 s each. Each phase step is 24 $\mu$m.  We took the single-shot (SS) data from this set by using the first phase step, so the SS is a single image with 15 s exposure. The SS projections therefore received one-fifth of the PS exposure for this case.

To enable CT comparisons, we took a set of PS projections at 230 angles, with 5 phase-steps of 5\,s each on another day (\textbf{Day B}). We also took a third (\textbf{Day C}) set with single-shot 230 projections of 1 $\times$ 15\,s exposure each. Day B and C had the same phantom as Day A but at a different rotation. 

%%%%%%%%%%%%%%%%%%%%%%%%%%%%%%%%%%%%%%%%%%%%%%%%%%%%%%%%%%%%

\section{Results}
\label{sec:Radiograph results}

\begin{figure*}[htbp]
    \centering

    % First row: Reference
    \begin{subfigure}[t]{0.32\textwidth}
        \centering
        \vspace{0pt}
        \includegraphics[width=\linewidth]{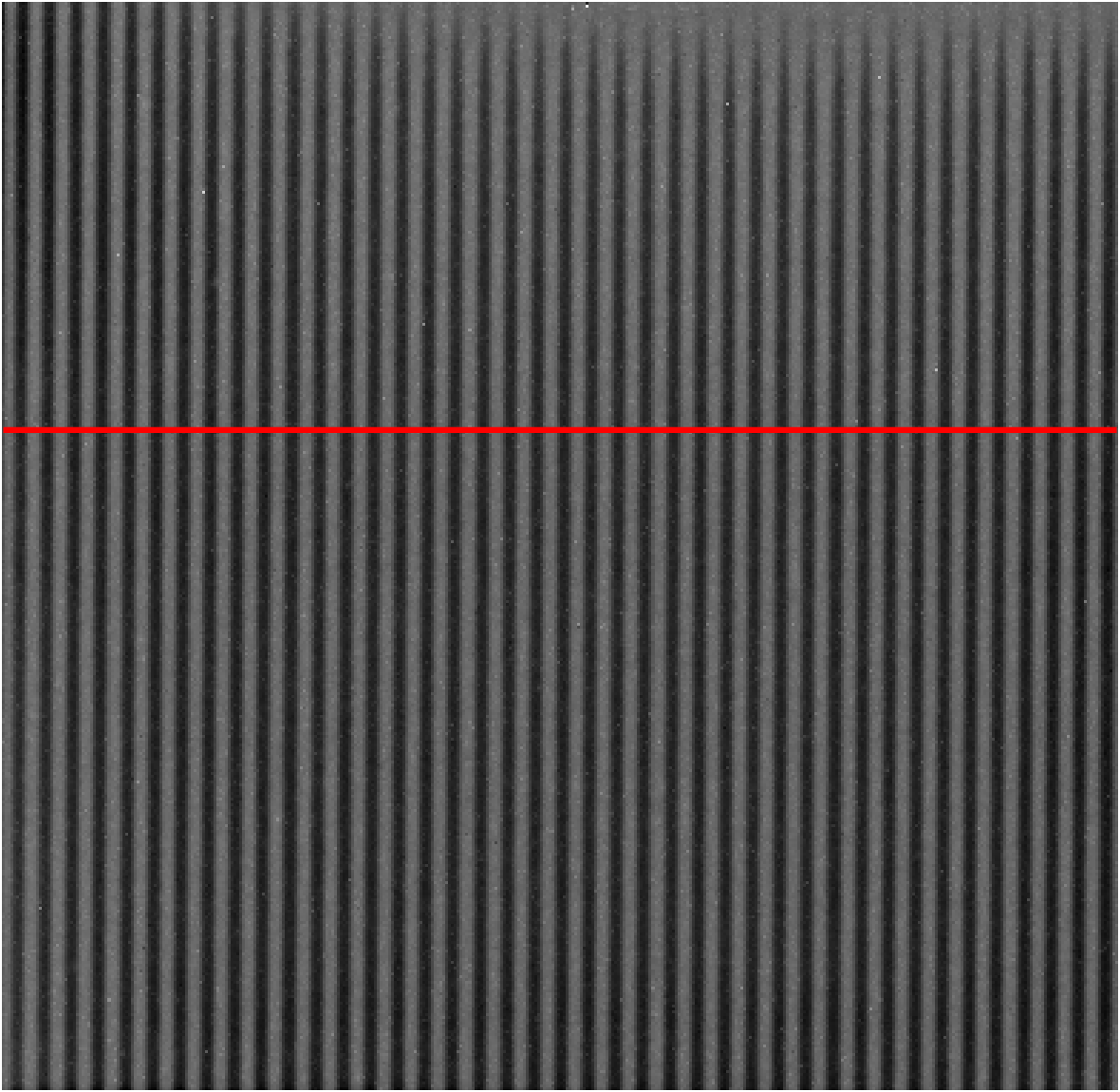}
        \caption{Reference image ($I^{\mathrm{meas}}_{\mathrm{ref}}$) with selected line.}
        \label{fig:reference_line}
    \end{subfigure}%
    \hfill
    \begin{subfigure}[t]{0.65\textwidth}
        \centering
        \vspace{25pt}
        \includegraphics[width=\linewidth]{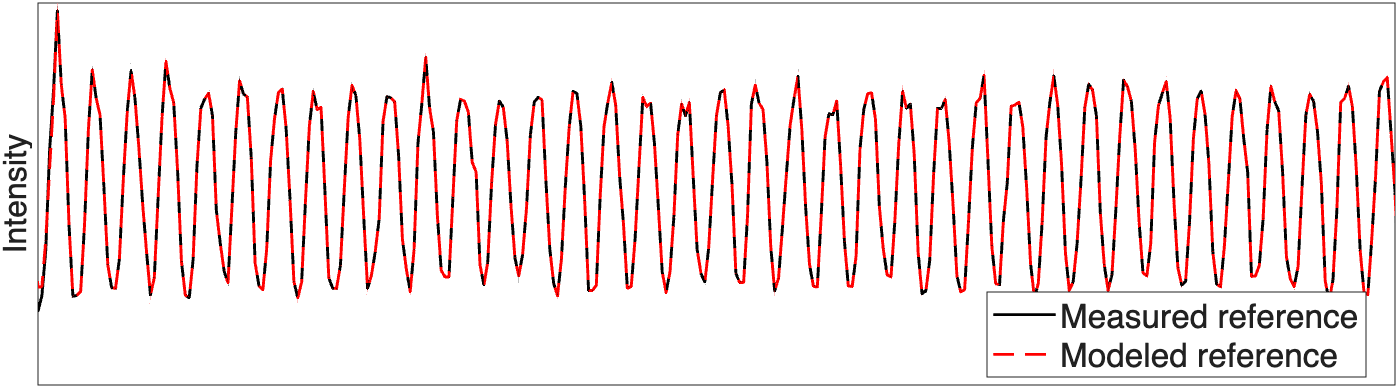}
        \caption{Measured and modeled reference intensity.}
        \label{fig:reference_model_fit}
    \end{subfigure}%

    \par\vspace{0.3cm}

    % Second row: Object
    \begin{subfigure}[t]{0.32\textwidth}
        \centering
        \vspace{0pt}
        \includegraphics[width=\linewidth]{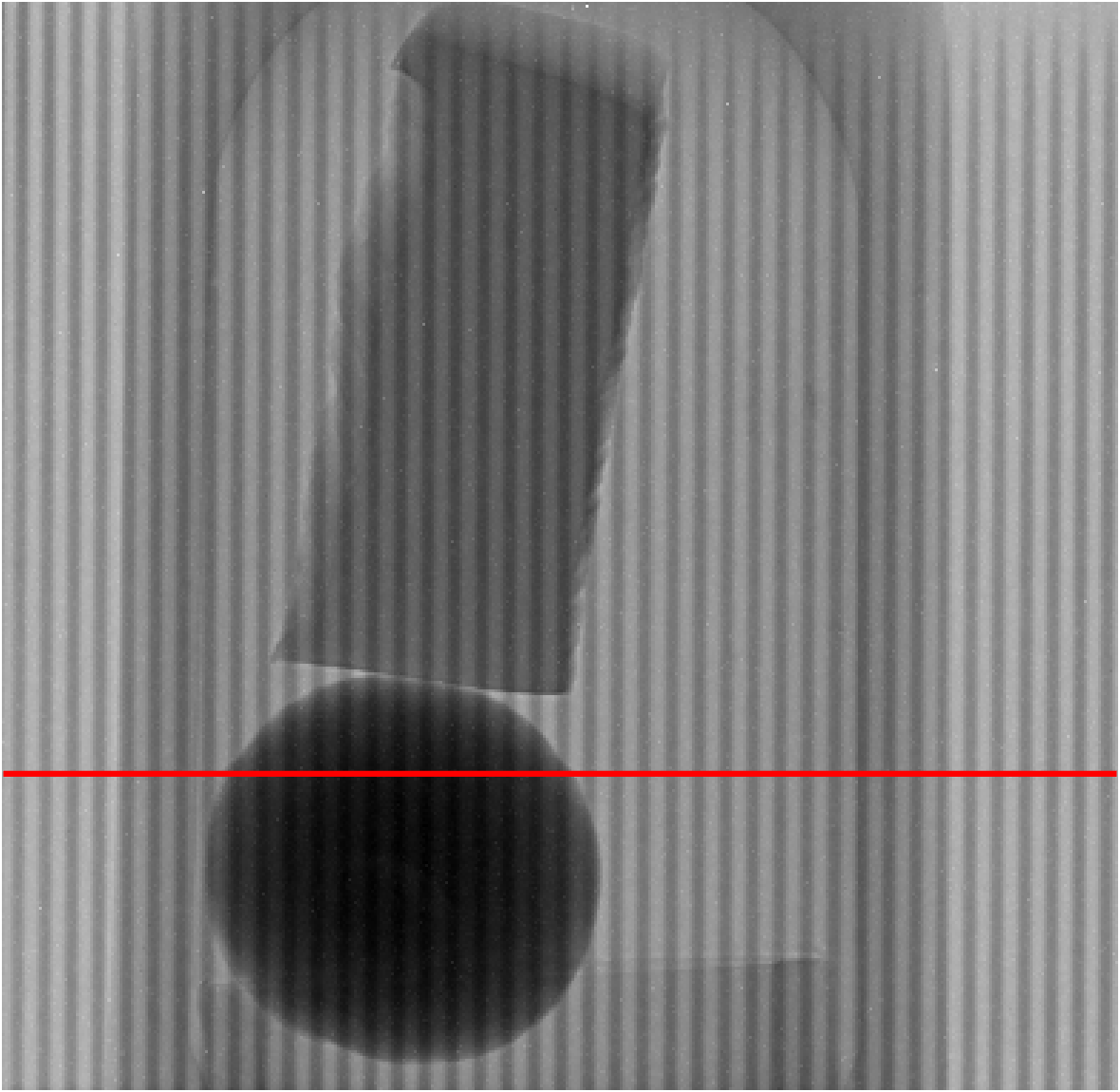}
        \caption{Object image ($I^{\mathrm{meas}}_{\mathrm{obj}}$) with selected line.}
        \label{fig:object_line}
    \end{subfigure}%
    \hfill
    \begin{subfigure}[t]{0.65\textwidth}
        \centering
        \vspace{25pt}
        \includegraphics[width=\linewidth]{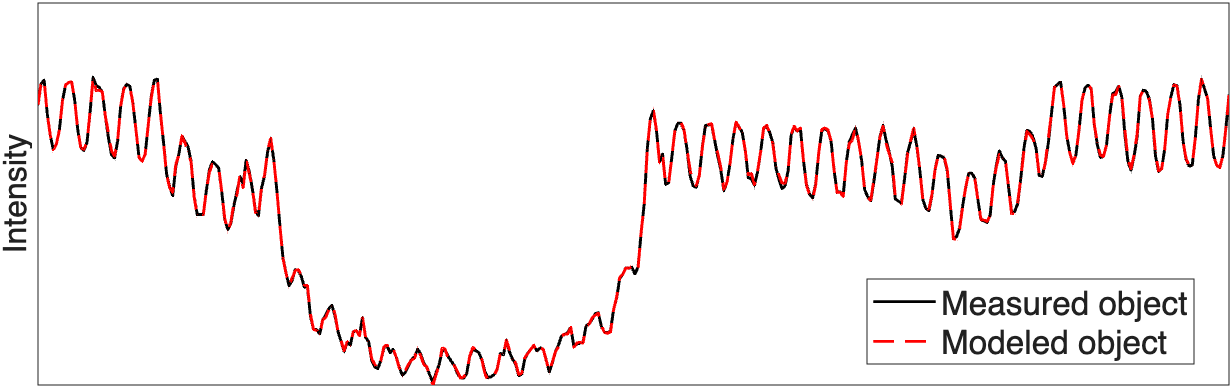}
        \caption{Measured and modeled object intensity.}
        \label{fig:object_model_fit}
    \end{subfigure}%

    \caption{Comparison of measured and modeled reference and object intensity profiles.}
    \label{fig:model_validation}
\end{figure*}

Figures \ref{fig:reference_model_fit} and \ref{fig:object_model_fit} show the final model fit (after attenuation and dark-field) for a line profile through reference and object images. The modeled fit uses Eq. \ref{eq:reference_signal} with the recovered amplitude, bias and initial phase. The object modeled fit uses the methods outlined in previous section to recover $\mu T$ and $S$. 

%Results for object modeling

\begin{figure*}[h]

    \centering

    % First row: Attenuation
    \begin{subfigure}[t]{0.32\textwidth}
        \centering
        \vspace{0pt}
        \includegraphics[width=\linewidth]{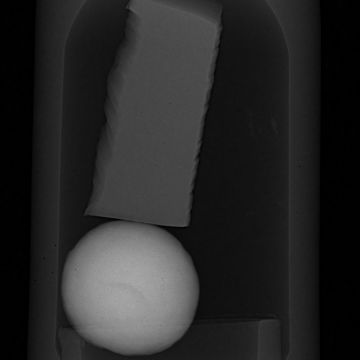}
        \caption{Attenuation image using phase-stepping (PS) acquisition.}
        \label{fig:muT_PS}
    \end{subfigure}%
    \hfill
    \begin{subfigure}[t]{0.32\textwidth}
        \centering
        \vspace{0pt}
        \includegraphics[width=\linewidth]{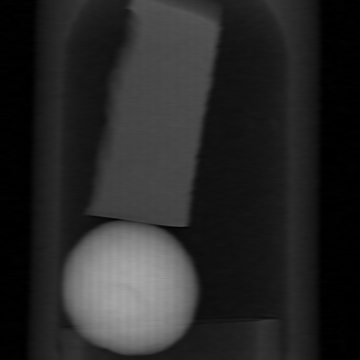}
        \caption{Attenuation image using Fourier analysis of a single-shot (SS-FT) acquisition.}
        \label{fig:muT_FFT}
    \end{subfigure}%
    \hfill
    \begin{subfigure}[t]{0.32\textwidth}
        \centering
        \vspace{0pt}
        \includegraphics[width=\linewidth]{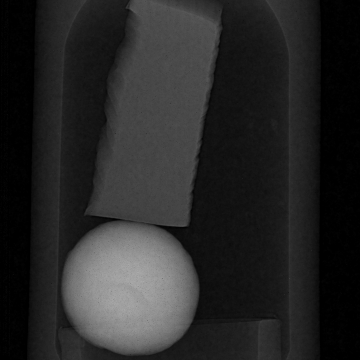}
        \caption{Attenuation image using iterative recovery from a single-shot (SS-IR) acquisition.}
        \label{fig:muT_IR}
    \end{subfigure}%

    \par\vspace{0.3cm}

    % Second row: difference attenuation
    \begin{subfigure}[t]{0.33\textwidth}
        \centering
        \vspace{0pt}
        \includegraphics[width=\linewidth]{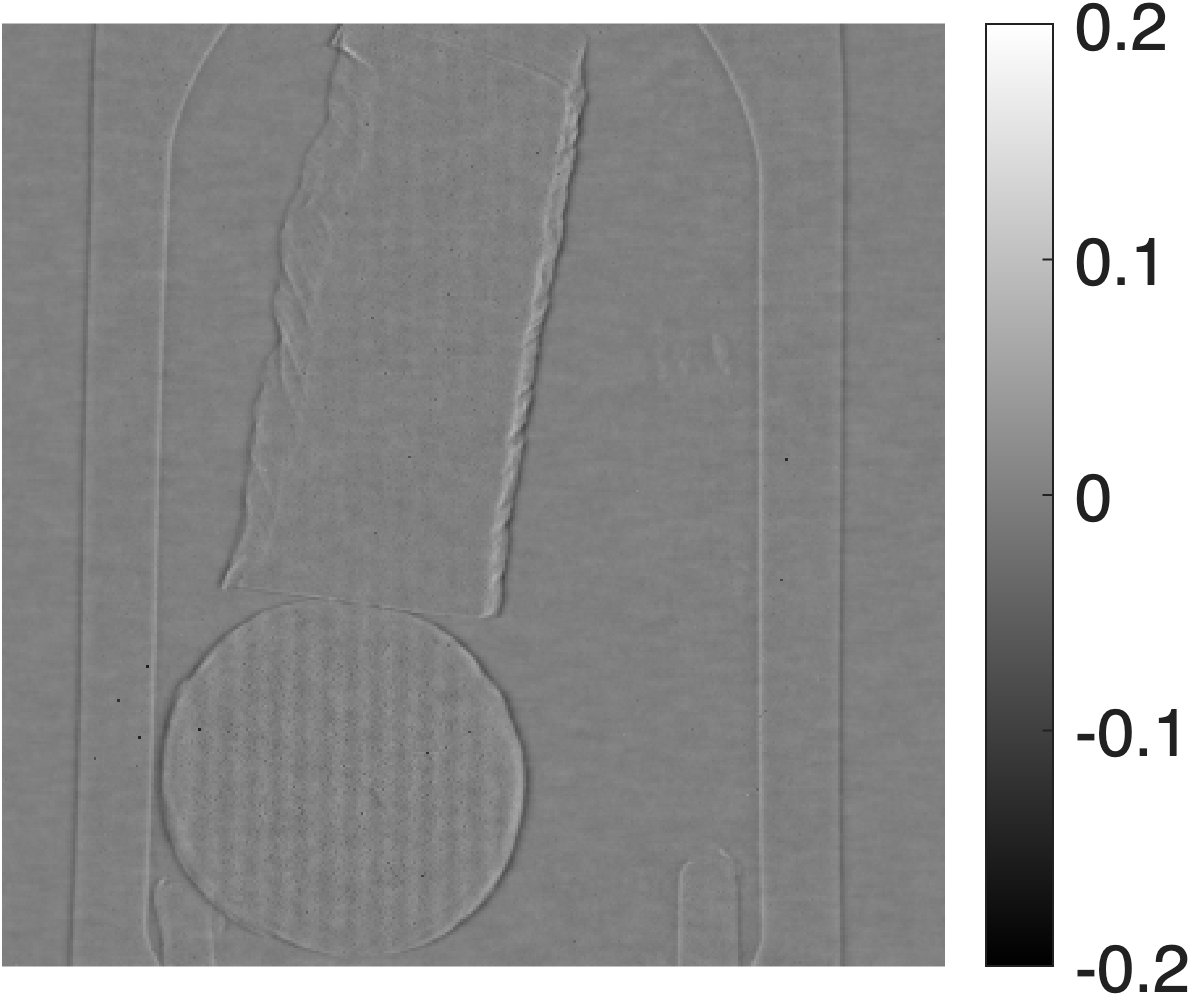}
        \caption{Difference between PS and SS-FT attenuation image.}
        \label{fig:muT_PSminusFT}
    \end{subfigure}%
    \hfill
    \begin{subfigure}[t]{0.33\textwidth}
        \centering
        \vspace{0pt}
        \includegraphics[width=\linewidth]{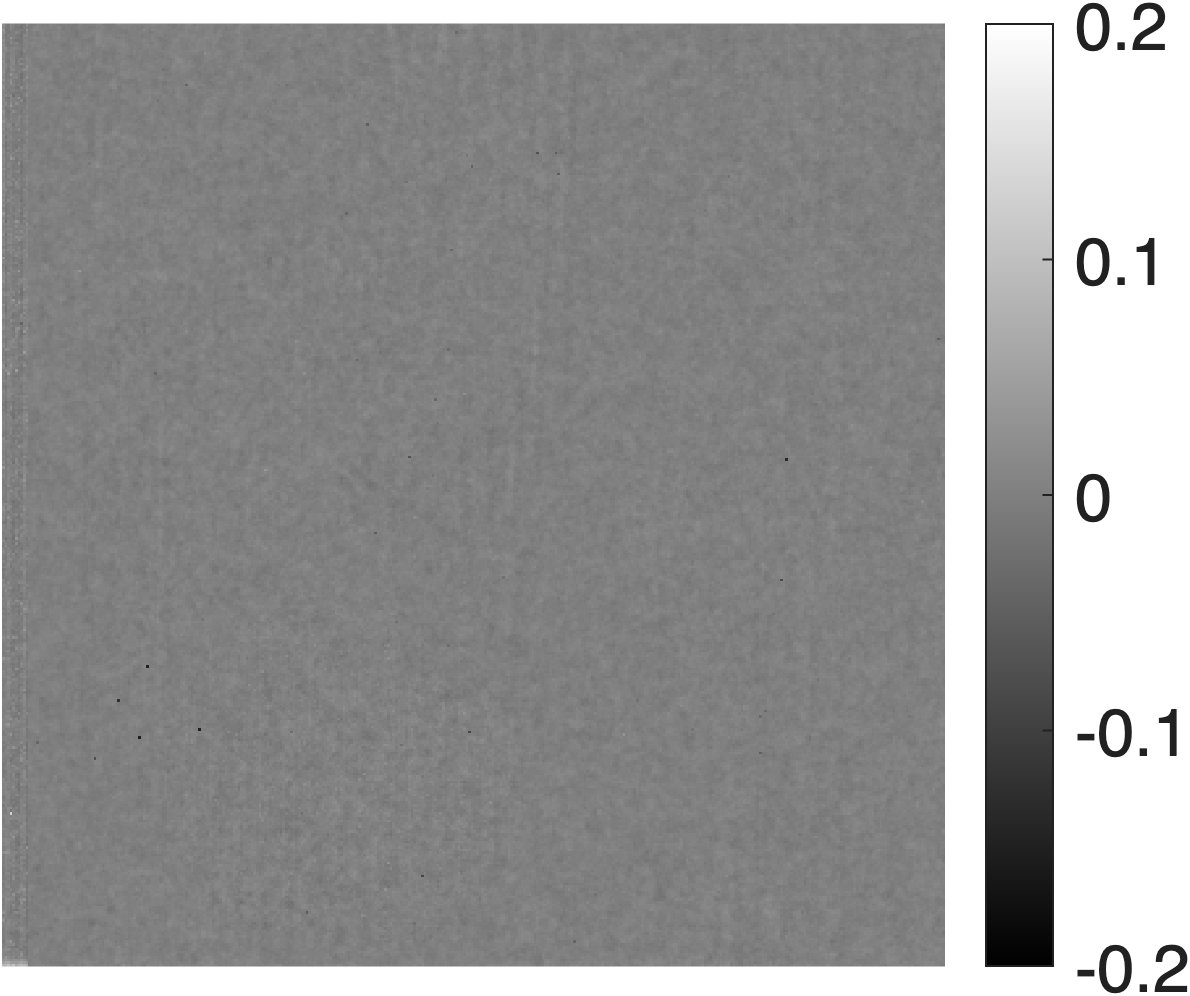}
        \caption{Difference between PS and SS-IR attenuation image.}
        \label{fig:muT_PSminusIR}
    \end{subfigure}%
    \hfill
    \begin{subfigure}[t]{0.32\textwidth}
        \centering
        \vspace{0pt}
        \includegraphics[width=\linewidth, height= 0.9\linewidth]{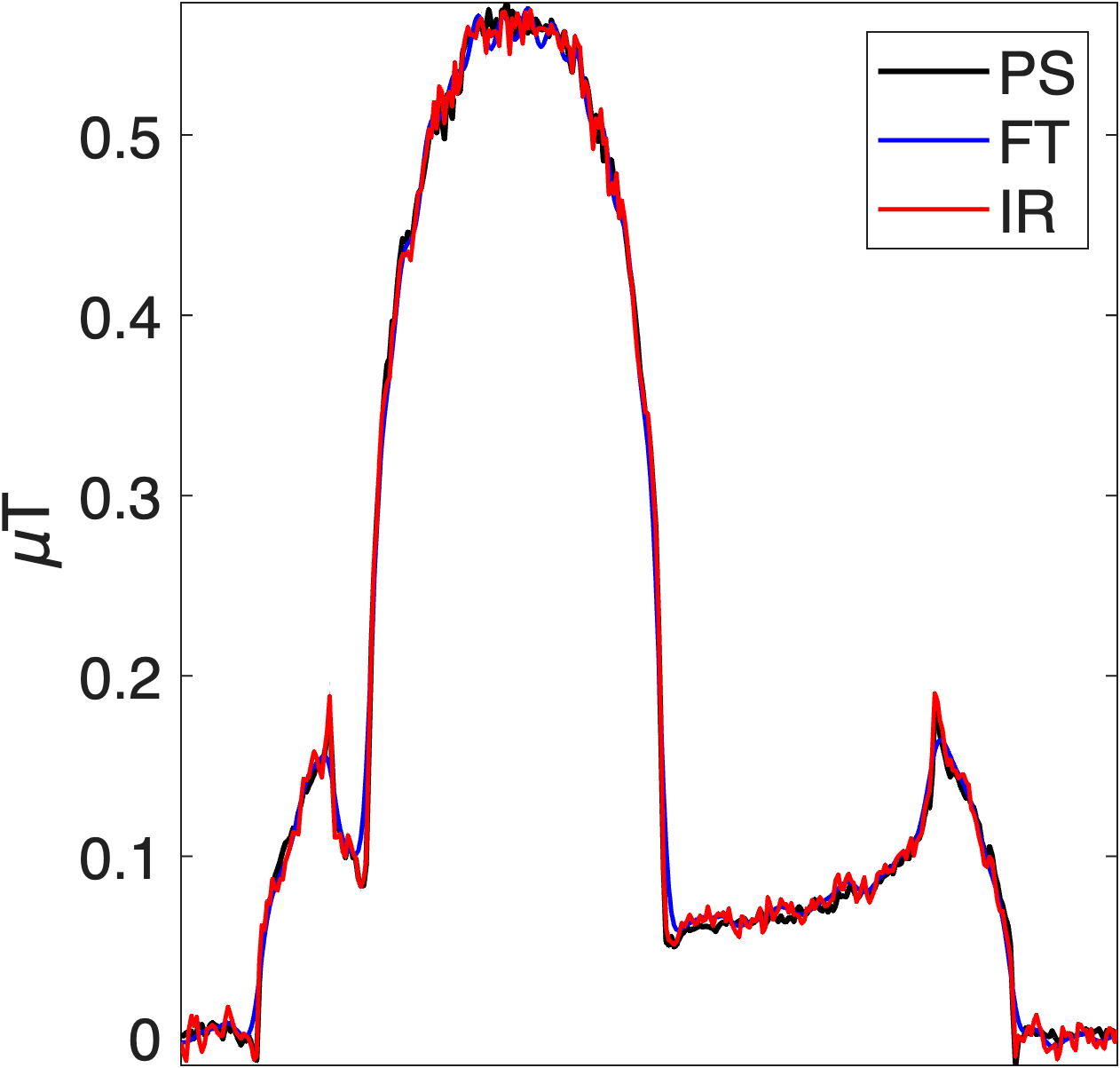}
        \caption{Line profile from images to compare attenuation recovery for PS, SS-FT and SS-IR methods}
        \label{fig:S_IR}
    \end{subfigure}%

    \caption{Comparison of attenuation radiographs reconstructed using phase stepping (PS), single-shot Fourier analysis (SS-FT), and single-shot iterative recovery (SS-IR). The range is [0, 1.2] and the line profile is horizontal through the alumina sphere.}
    \label{fig: attenuation recovery}
\end{figure*}

The results for the recovery of the attenuation image ($\mu T)$ are shown in Figure \ref{fig: attenuation recovery}. The phase-step (PS) acquisition consisted of 5 phase-steps of 15 s each. This is compared with the single-shot (SS) acquisition recovered with Fourier analysis (SS-FT) and iterative recovery (SS-IR). The single-shot cases acquired a single image with 15 s exposure. The PS recovery used was that described by Marathe \textit{et al.} \cite{bib:Marathe}. For Fourier based (SS-FT) recovery  the zeroth and first harmonics were isolated using Gaussian column filters in the Fourier domain. The Gaussian bandwidths were selected as fractions of the fundamental carrier frequency ($f_0=1/P_d)$, with 0.60 for the zeroth harmonic and asymmetric bandwidth fractions totaling 0.65 for the first harmonic. The filter bandwidth was selected to balance spatial resolution and harmonic overlap. The sample consisted of a porous alumina sphere and a rectangular PMMA block inside a plastic capsule. 

We show the difference images and a line profile to compare the results. The line profile shows that the methods agree closely as far as attenuation is considered. But the difference images in Figure \ref{fig:muT_PSminusFT} and \ref{fig:muT_PSminusIR} highlight significant systematic differences in the image recovery process. The Fourier method had remnant differences and stripe artifacts while the difference image between PS and SS-IR was small and uniform.

\begin{figure*}[h]
    \centering
    % First row: Dark-field
    \begin{subfigure}[t]{0.32\textwidth}
        \centering
        \vspace{0pt}
        \includegraphics[width=\linewidth]{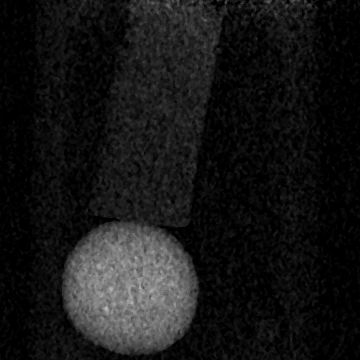}
        \caption{$S$ image using phase-stepping (PS) acquisition.}
        \label{fig:S_PS}
    \end{subfigure}%
    \hfill
    \begin{subfigure}[t]{0.32\textwidth}
        \centering
        \vspace{0pt}
        \includegraphics[width=\linewidth]{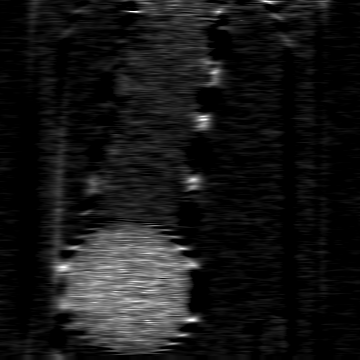}
        \caption{$S$ image using Fourier analysis for a single-shot (SS-FT) acquisition.}
        \label{fig:S_FFT}
    \end{subfigure}%
    \hfill
    \begin{subfigure}[t]{0.32\textwidth}
        \centering
        \vspace{0pt}
        \includegraphics[width=\linewidth]{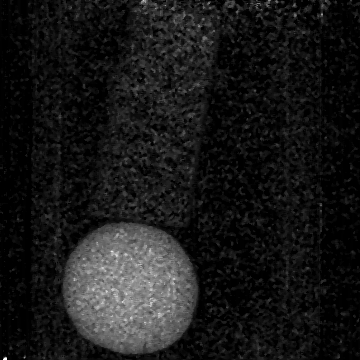}
        \caption{S image using iterative recovery from a single-shot (SS-IR) acquisition.}
        \label{fig:S_IR}
    \end{subfigure}%

    \par\vspace{0.3cm}

    % Second row: Dark-field
    \begin{subfigure}[t]{0.34\textwidth}
        \centering
        \vspace{0pt}
        \includegraphics[width=\linewidth]{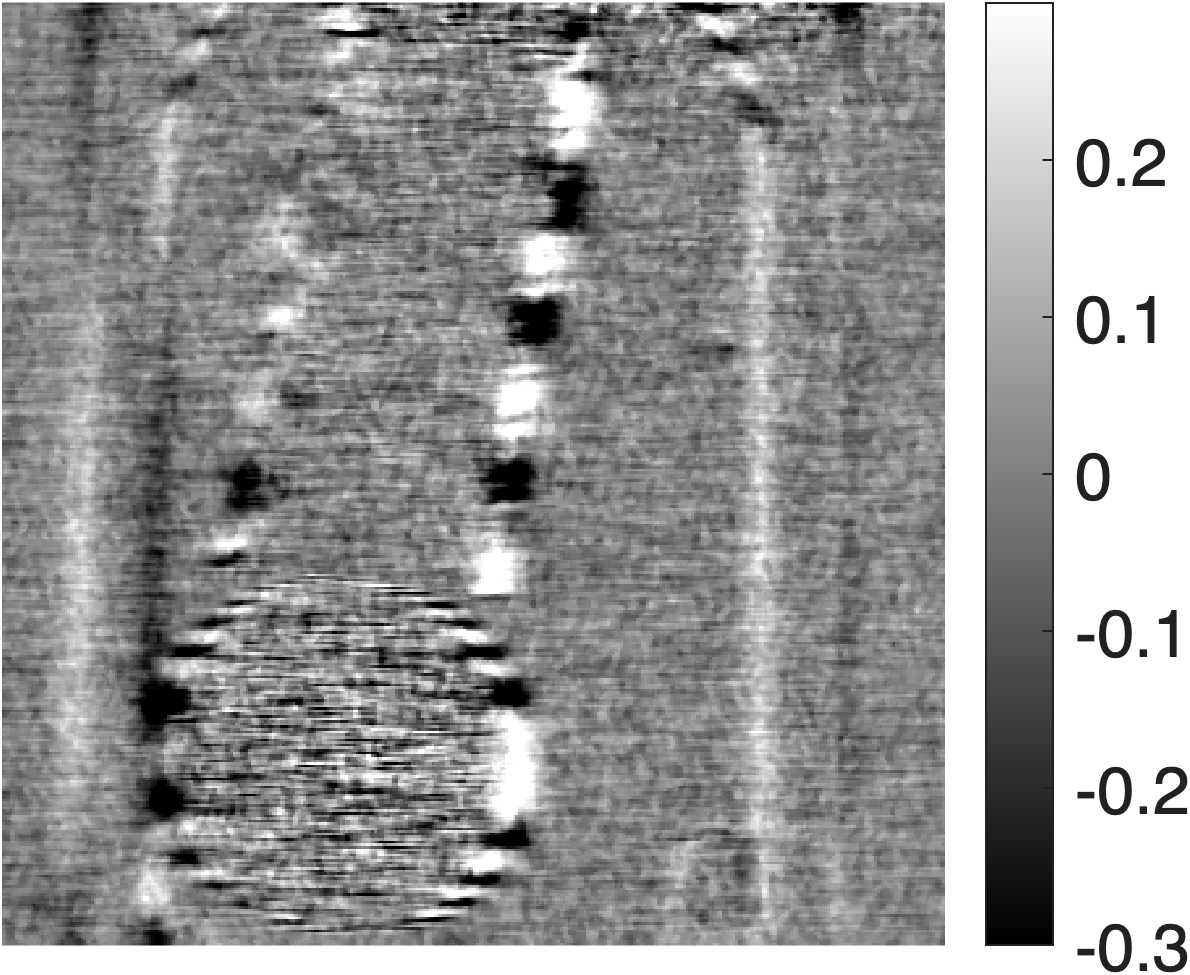}
        %\caption{Dark-field image using phase-stepping (PS) acquisition.}
        \caption{ Difference of $S$ images with (PS) and SS-FT acquisitions.}
        \label{fig:S_PSminusFT}
    \end{subfigure}%
    \hfill
    \begin{subfigure}[t]{0.34\textwidth}
        \centering
        \vspace{0pt}
        \includegraphics[width=\linewidth]{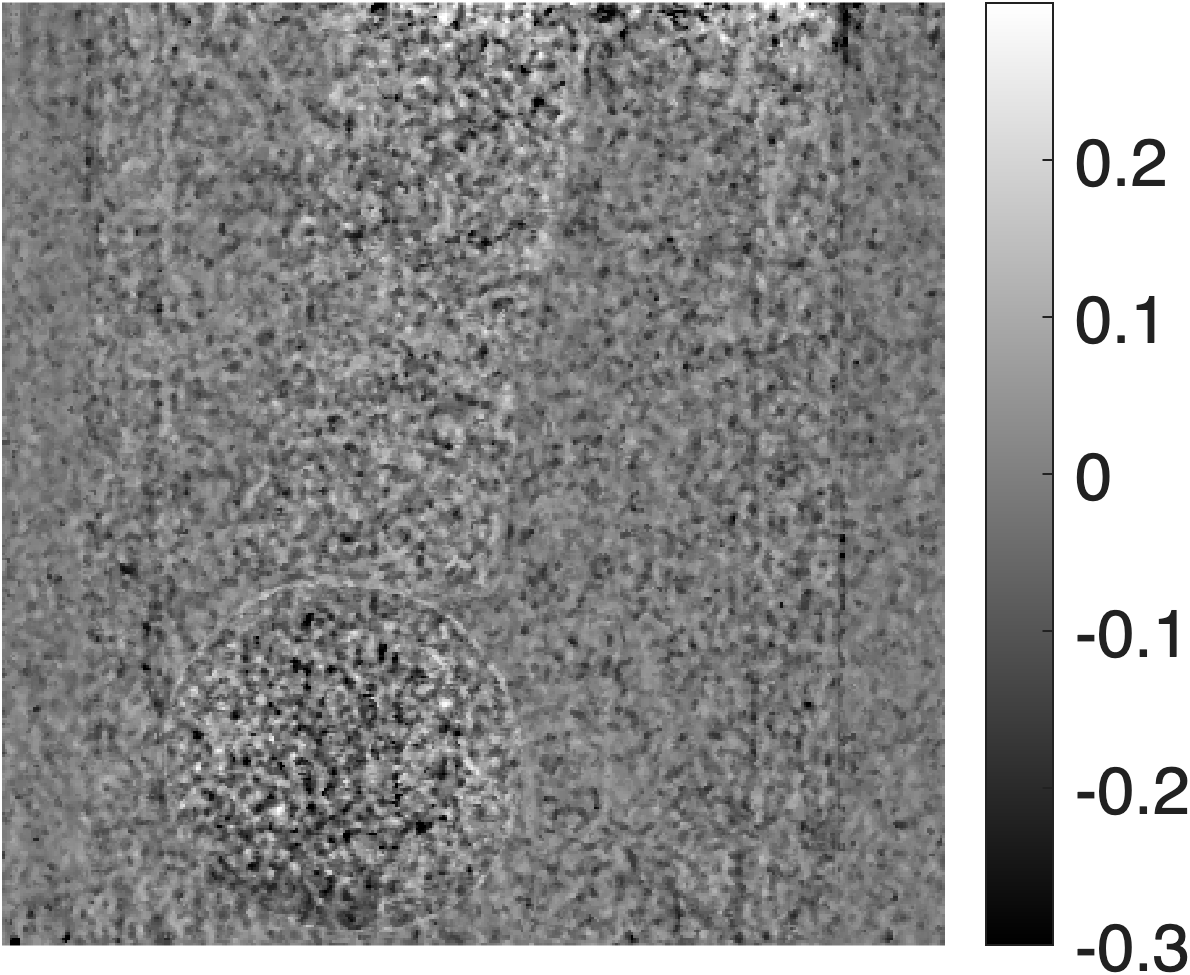}
        %\caption{Dark-field image using Fourier analysis of a single-shot (SS-FT) acquisition.}
         \caption{ Difference of $S$ images recovered with PS and SS-IR}
       
        \label{fig:S_PSminusIR}
    \end{subfigure}%
    \hfill
    \begin{subfigure}[t]{0.32\textwidth}
        \centering
        \vspace{0pt}
        \includegraphics[
        width=\linewidth,
        height= 0.9\linewidth
    ]{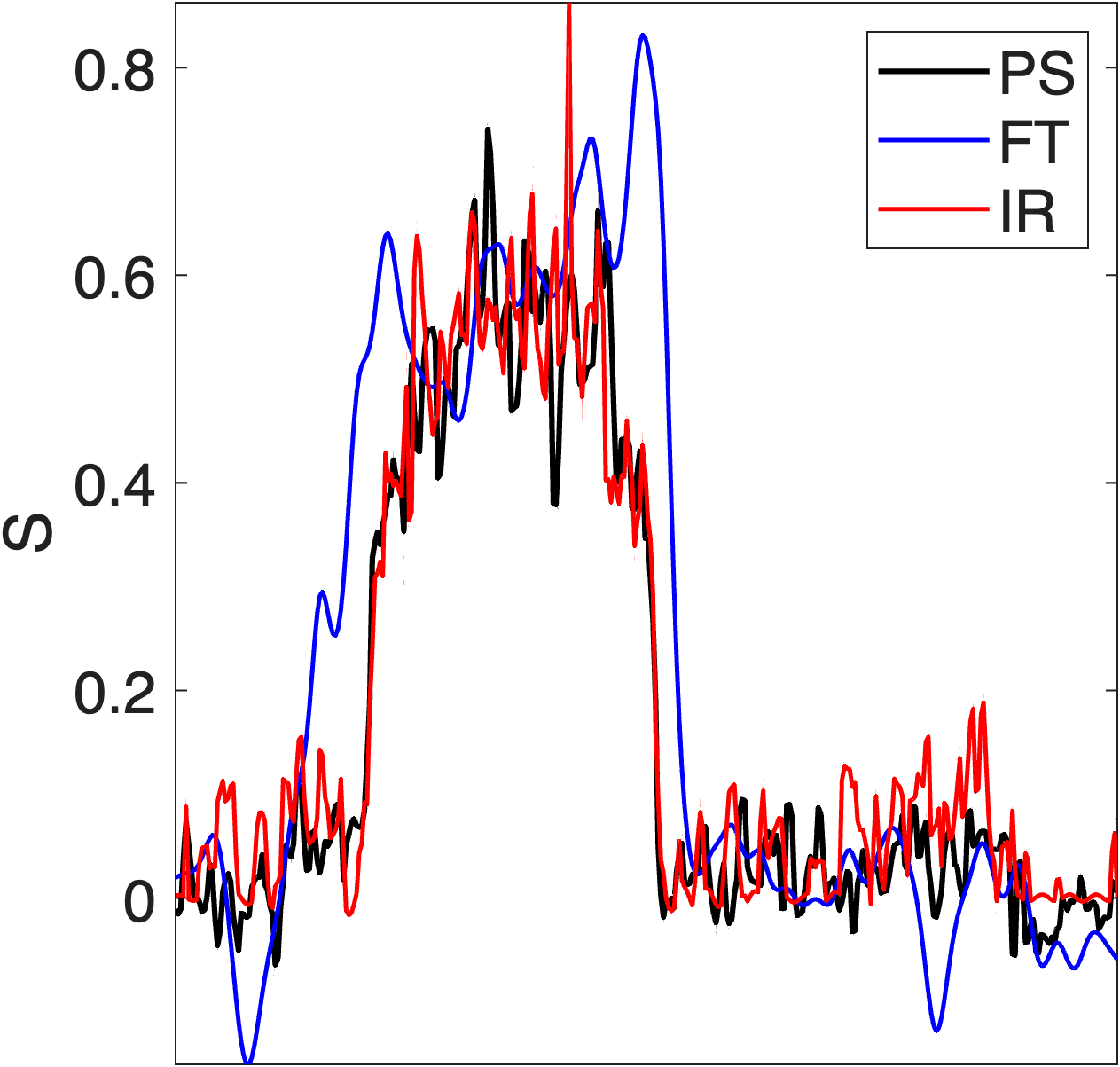}
        \caption{ Line profile from images to compare dark-field recovery for PS, SS-FT and SS-IR methods.}
        \label{fig:S_line_profile}
    \end{subfigure}%

    \caption{Comparison of dark-field radiographs reconstructed using phase stepping (PS), single-shot Fourier analysis (SS-FT), and single-shot iterative recovery (SS-IR). The range is [0, 1.2], the line profile is horizontal through the alumina sphere.}
    \label{fig:S_recovery}
\end{figure*}

The recovery of the dark-field parameter, $S$ is shown in Figure \ref{fig:S_recovery}.  
The dark-field signal undergoes light median filtering [3 $\times$ 3] to remove outliers. The median filter was applied for both PS and SS-IR method for quantitative comparisons. Again the PS, SS-FT and SS-IR are compared. SS-FT suffers from severe artifacts. 
The difference images in Figure \ref{fig:S_PSminusFT} and \ref{fig:S_PSminusIR} highlight the difference from the PS image. The PS image itself is noisy and therefore the difference image is not too helpful. However it is still helpful to visualize artifacts.  As seen in Figure \ref{fig:S_PSminusFT}, SS-FT had severe artifacts at the edges. The differences shown in Figure \ref{fig:S_PSminusIR} are subtle and on the average the noisy profiles match between these, unlike the SS-FT profile. 
The non-zero dark-field signal from the PMMA block is likely due to the presence of beam-hardening-induced dark-field. This is especially important because of the presence of low energies in the x-ray spectrum. 
A similar effect in solid PMMA was experimentally demonstrated by
Tang \textit{et al.} \cite{bib:Tang2023BeamHardening}.

%todo - SPS - SIR - SFT

For quantitative analysis, PS and SS-IR method are compared in Table \ref{tab:image_metrics_attn} for attenuation and \ref{tab:image_metrics_darkfield} for dark-field. The first pair of columns compares PS with 5 phase-steps of 24 $\mu$m each with a 15\,s exposure (Day A dataset, as explained in Experimental section). In the second pair,  
PS (5 phase steps of 24 $\mu$m, 5\,s each; Day B) is compared with single-shot acquisition (Day C). 

For comparison, two different ROIs were chosen (omitted from images for clarity): the first one is on the PMMA block (ROI$_\mathrm{PMMA}$) and the second one is in the alumina sphere (ROI$_\mathrm{Sph}$). The air outside the capsule was chosen as background.

%%%%%Table for quantitative metric

\begin{table}[h]
    \centering
    \caption{Comparison of image quality metrics for attenuation recovery.}
    \label{tab:image_metrics_attn}

    \begin{tabular}{|c||cc||cc|}
        \hline
        \rowcolor{gray!20}
        \hline

        \rowcolor{gray!20}
        Metric & PS(5$\times$15\,s) & SS-IR(1$\times$15\,s) & PS(5$\times$5\,s) & SS-IR(1$\times$15\,s) \\
     %   \rowcolor{gray!20}
      %        &  (Day A) & & (Day B) & (Day C) \\
        \rowcolor{gray!20}
        & \multicolumn{2}{c||}{(Day A)} & (Day B) & (Day C) \\
        \hline

        Mean ± St. Dev.(ROI$_\mathrm{PMMA}$)& 0.276 ± 0.0066 & 0.276 ± 0.0087 & 0.217 ± 0.0071 & 0.213 ± 0.0085 \\
        \hline
        Mean ± St. Dev.(ROI$_\mathrm{Sph}$)& 0.616 ± 0.0172 & 0.615 ± 0.0189 & 0.607 ± 0.0238 & 0.607 ± 0.0235 \\
         \hline
        CNR(ROI$_\mathrm{PMMA}$) & 38.51 & 26.17 & 25.39 & 20.48 \\
         \hline
        CNR(ROI$_\mathrm{Sph}$) & 35.28 & 31.09 & 24.92 & 25.05 \\
    
        \hline
    \end{tabular}
\end{table}

\begin{table}[h]
    \centering
    \caption{Comparison of image quality metrics for dark-field recovery.}
    \label{tab:image_metrics_darkfield}

    \begin{tabular}{|c||cc||cc|}
        \hline
        \rowcolor{gray!20}
        \hline

        \rowcolor{gray!20}
        Metric & PS(5$\times$15\,s) & SS-IR(1$\times$15\,s) & PS(5$\times$5\,s) & SS-IR(1$\times$15\,s) \\
         \rowcolor{gray!20}
              &  \multicolumn{2}{c||}{(Day A)} & (Day B) & (Day C) \\
       
        \hline

        Mean ± St. Dev.(ROI$_\mathrm{PMMA}$)& 0.129 ± 0.042& 0.134 ± 0.077 & 0.109 ± 0.067 & 0.108 ± 0.072 \\
        \hline
        Mean ± St. Dev.(ROI$_\mathrm{Sph}$)& 0.610 ± 0.069 & 0.651 ± 0.089 & 0.620 ± 0.116 & 0.642 ± 0.093 \\
        \hline
        CNR(ROI$_\mathrm{PMMA}$) & 2.52 & 1.34 & 1.33 & 1.06\\
        \hline
        CNR(ROI$_\mathrm{Sph}$) & 8.10 & 6.61 & 4.94 & 6.23 \\
        \hline
    \end{tabular}
\end{table}

%%%%%%%%%%%%%%%%%%%%%%%%%%%%%%%%%%%%%%%%%%%

\begin{figure*}[t]
    \centering

    \makebox[\textwidth][c]{%
        \makebox[0.48\textwidth][c]{\textbf{Phase Stepping (PS)}}%
        \hfill
        \makebox[0.48\textwidth][c]{\textbf{Single-Shot (SS-IR)}}%
    }

    \vspace{0.3cm}

    \textbf{Attenuation CT ($\mu T$)}

    \vspace{0.1cm}

    \subcaptionbox{Axial\label{fig:PS_muT_axial}}[0.23\textwidth]{%
        \includegraphics[width=\linewidth]{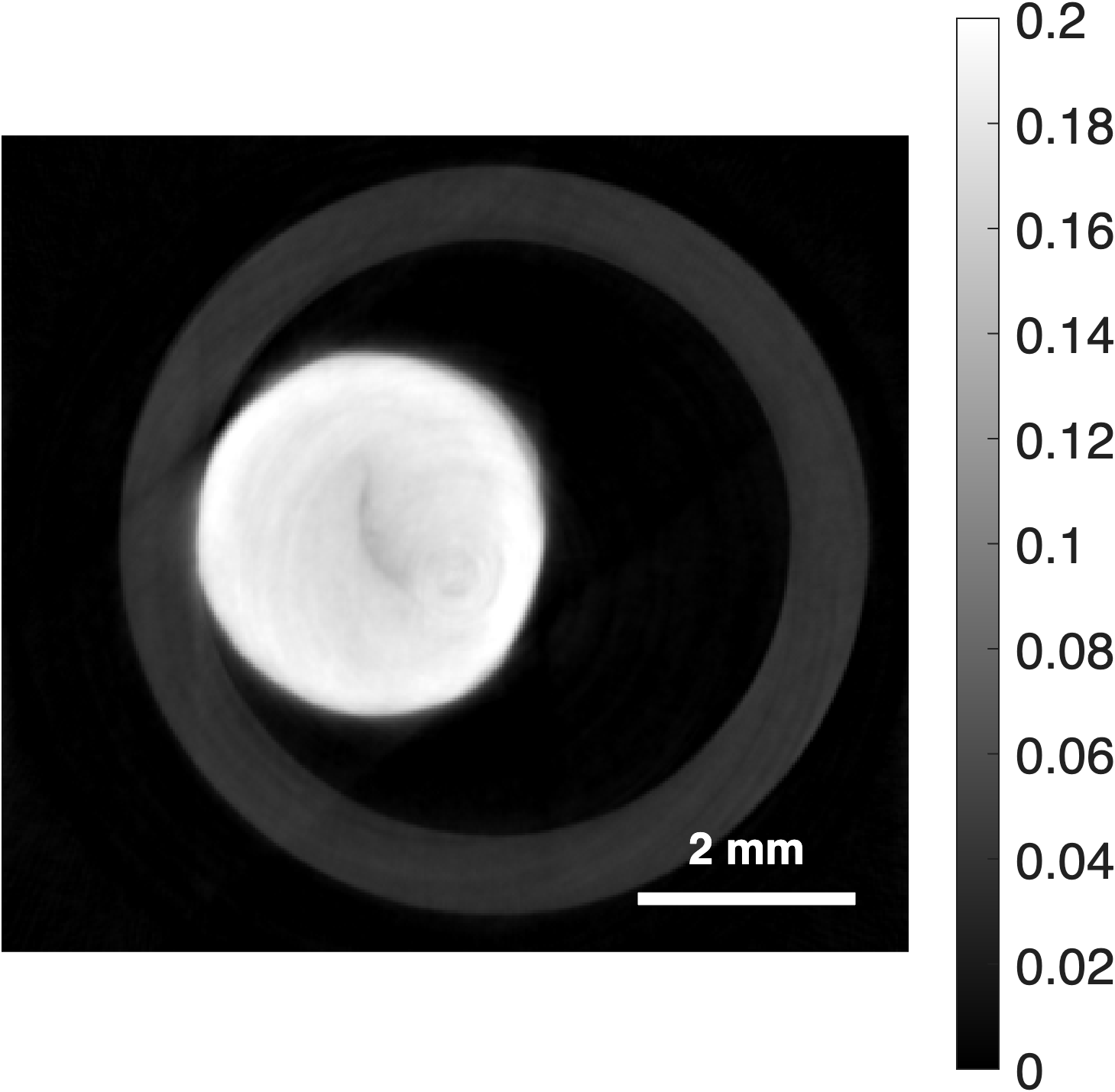}
    }%
    \hspace{0.008\textwidth}%
    \subcaptionbox{Coronal\label{fig:PS_muT_coronal}}[0.23\textwidth]{%
        \scalebox{1}[1.0]{%
            \includegraphics[width=\linewidth]{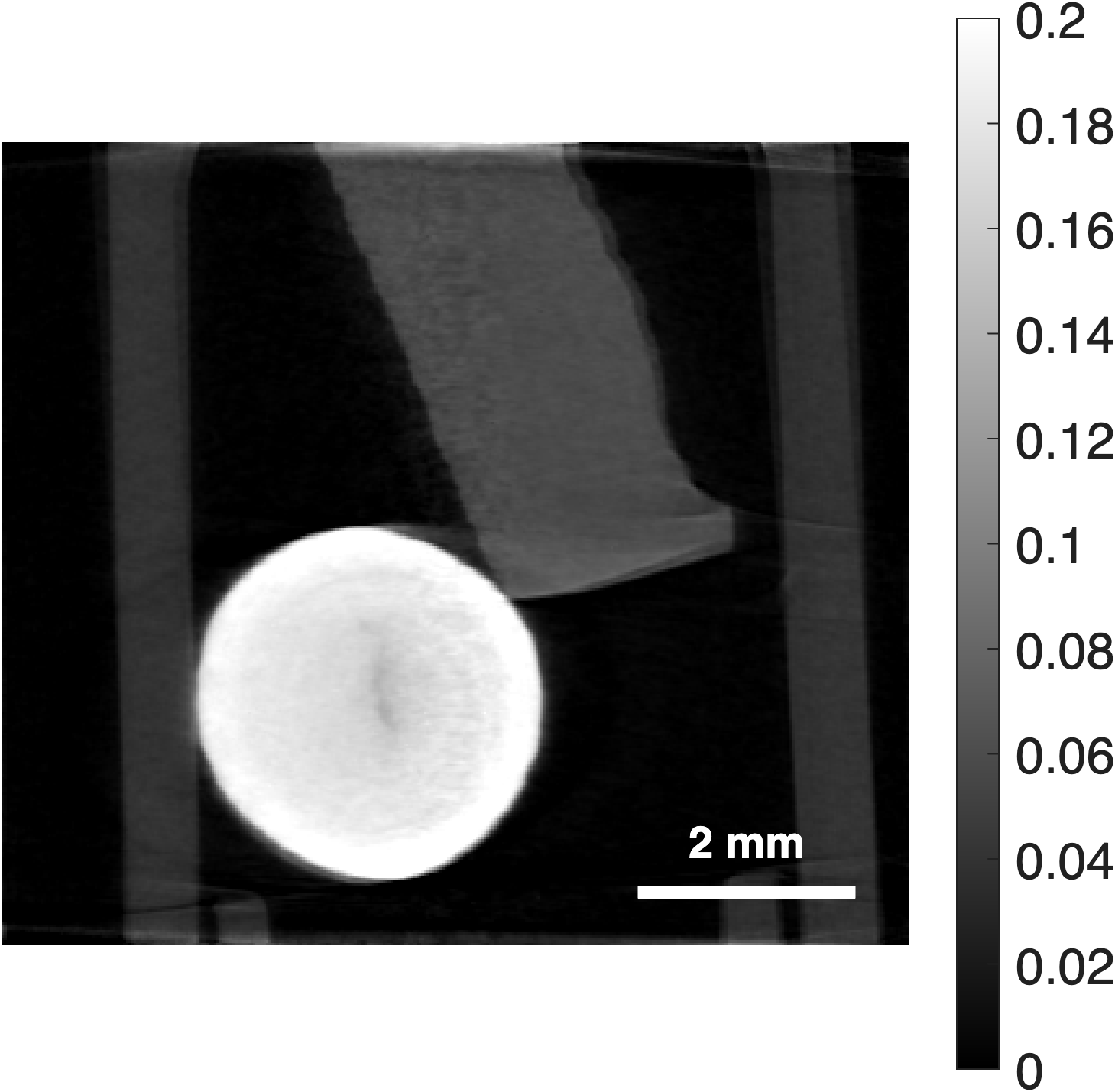}
        }
    }%
    \hspace{0.04\textwidth}%
    \subcaptionbox{Axial\label{fig:SS_muT_axial}}[0.23\textwidth]{%
        \includegraphics[width=\linewidth]{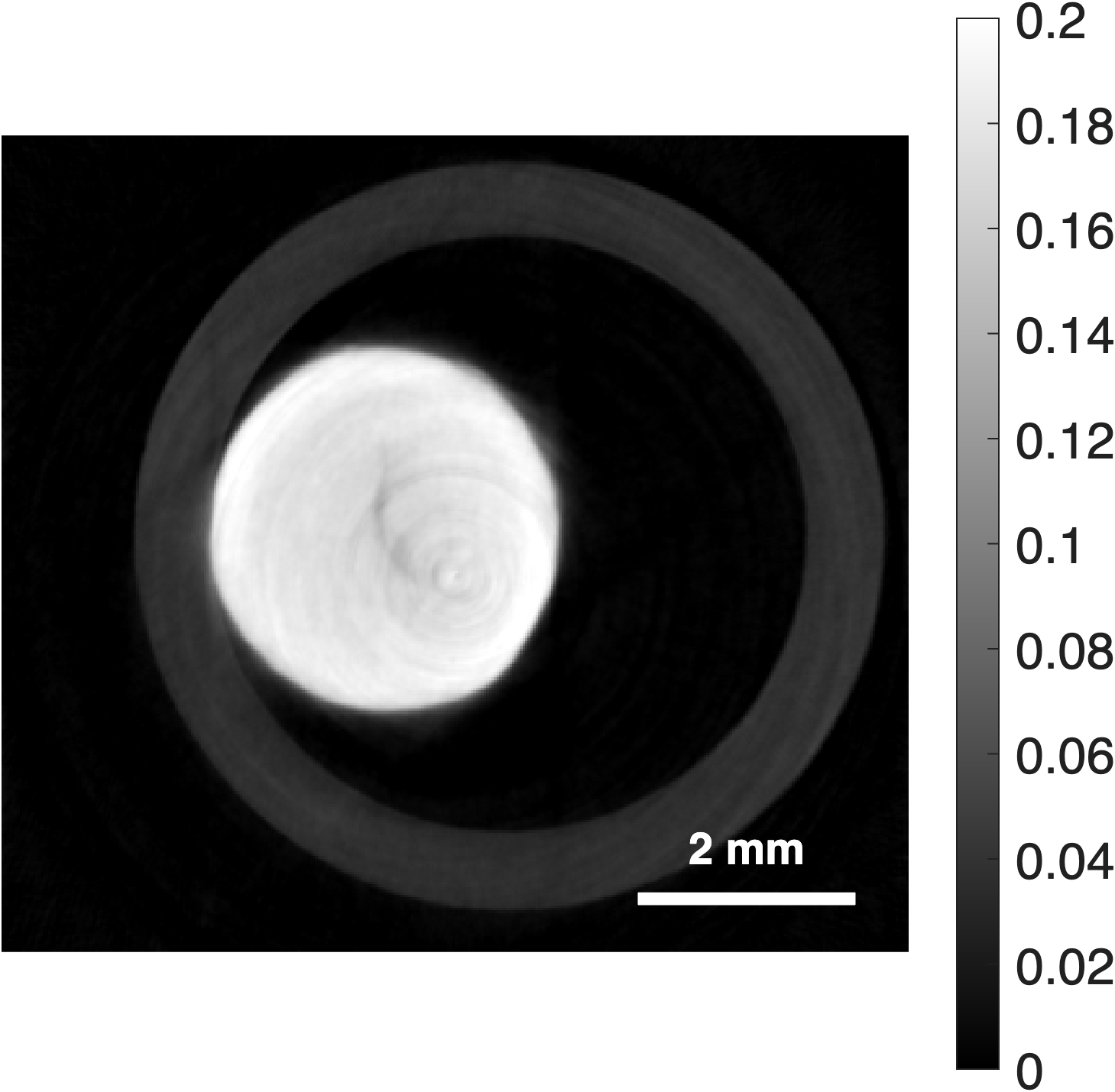}
    }%
    \hspace{0.008\textwidth}%
    \subcaptionbox{Coronal\label{fig:SS_muT_coronal}}[0.23\textwidth]{%
        \scalebox{1}[1.0]{%
            \includegraphics[width=\linewidth]{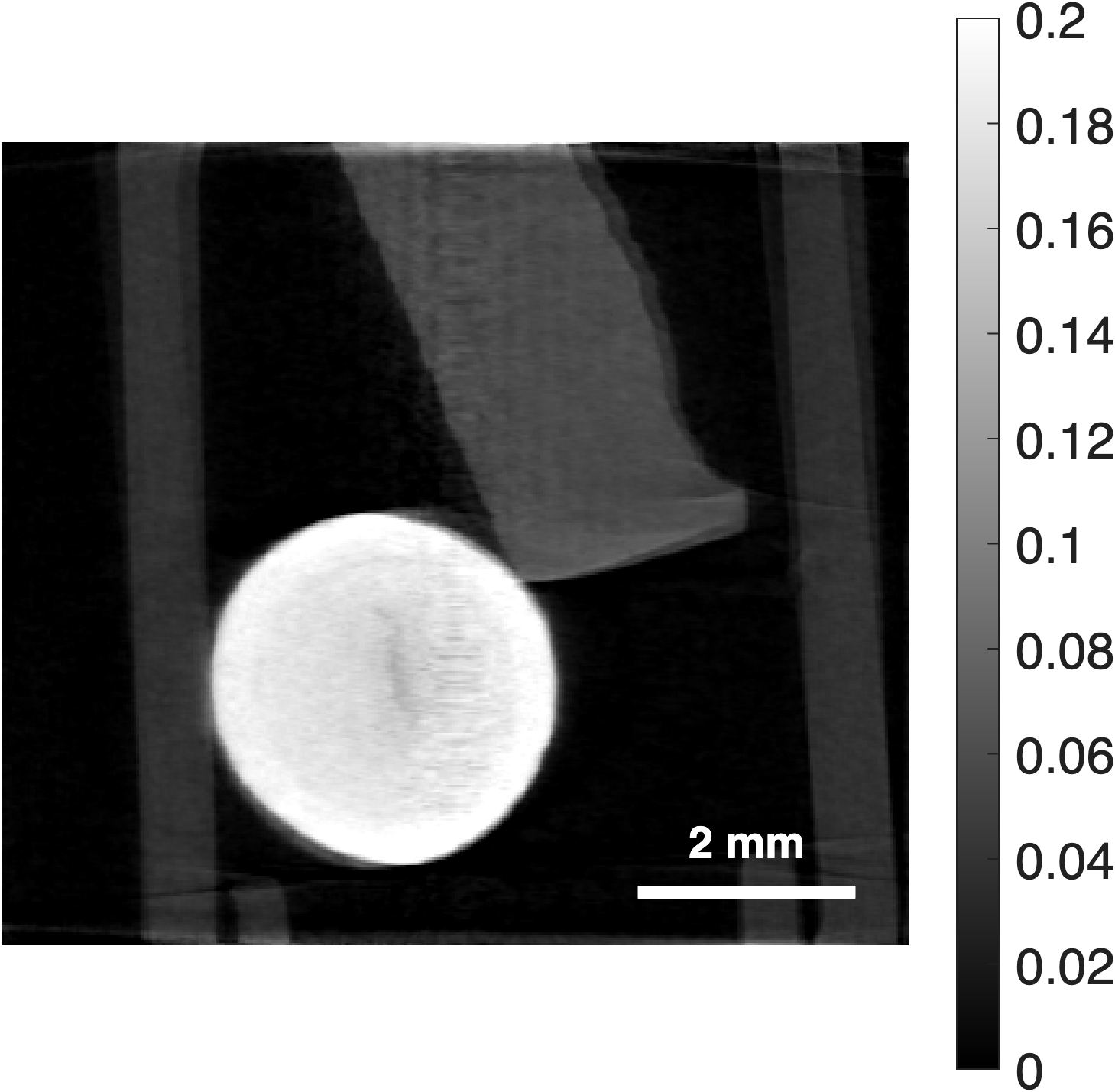}
        }
    }

    \par\vspace{0.35cm}

    \textbf{Dark-field CT ($S$)}

    \vspace{0.1cm}

    \subcaptionbox{Axial\label{fig:PS_S_axial}}[0.23\textwidth]{%
        \includegraphics[width=\linewidth]{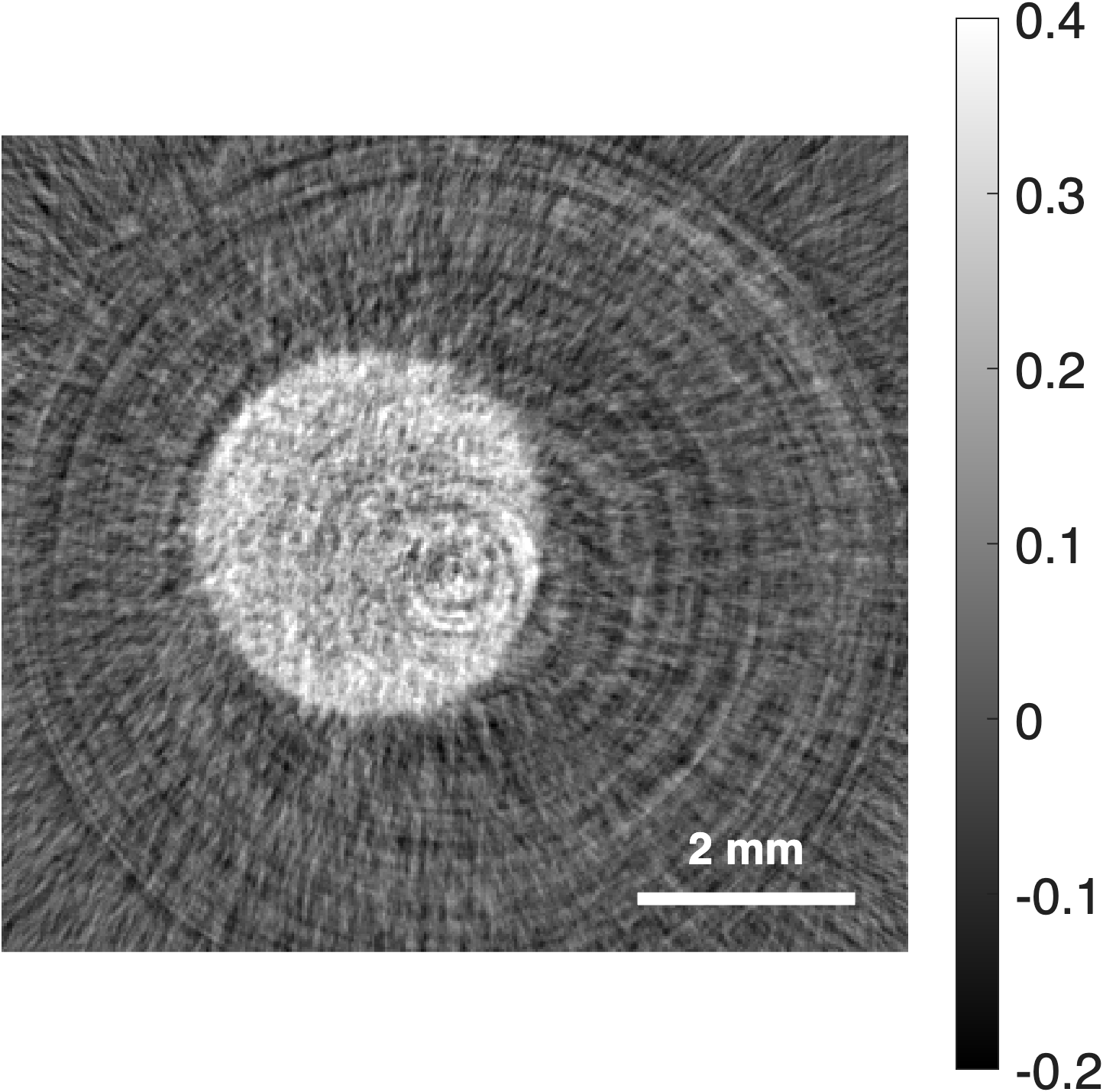}
    }%
    \hspace{0.008\textwidth}%
    \subcaptionbox{Coronal\label{fig:PS_S_coronal}}[0.23\textwidth]{%
        \scalebox{1}[1.0]{%
            \includegraphics[width=\linewidth]{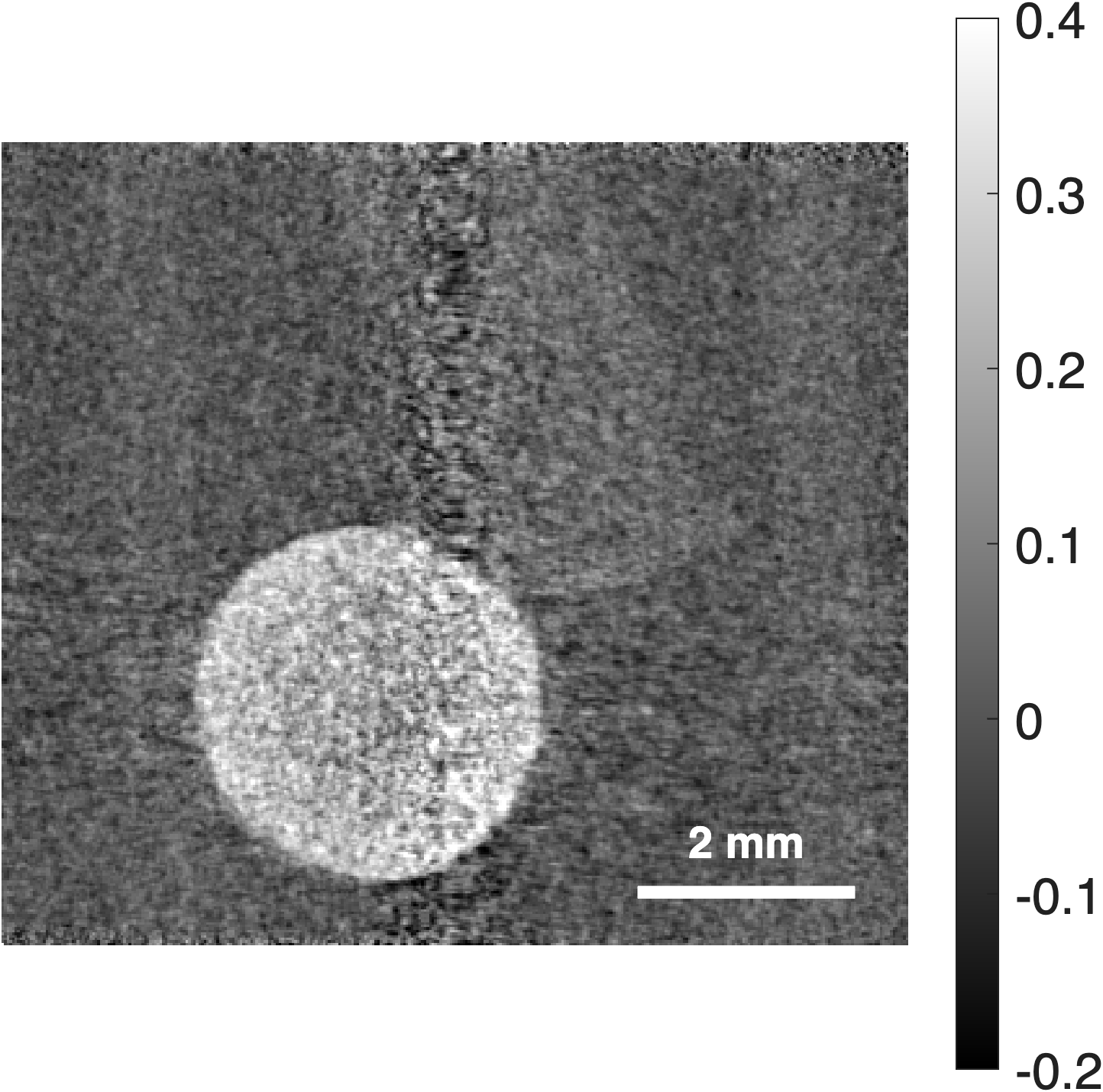}
        }
    }%
    \hspace{0.04\textwidth}%
    \subcaptionbox{Axial\label{fig:SS_S_axial}}[0.23\textwidth]{%
        \includegraphics[width=\linewidth]{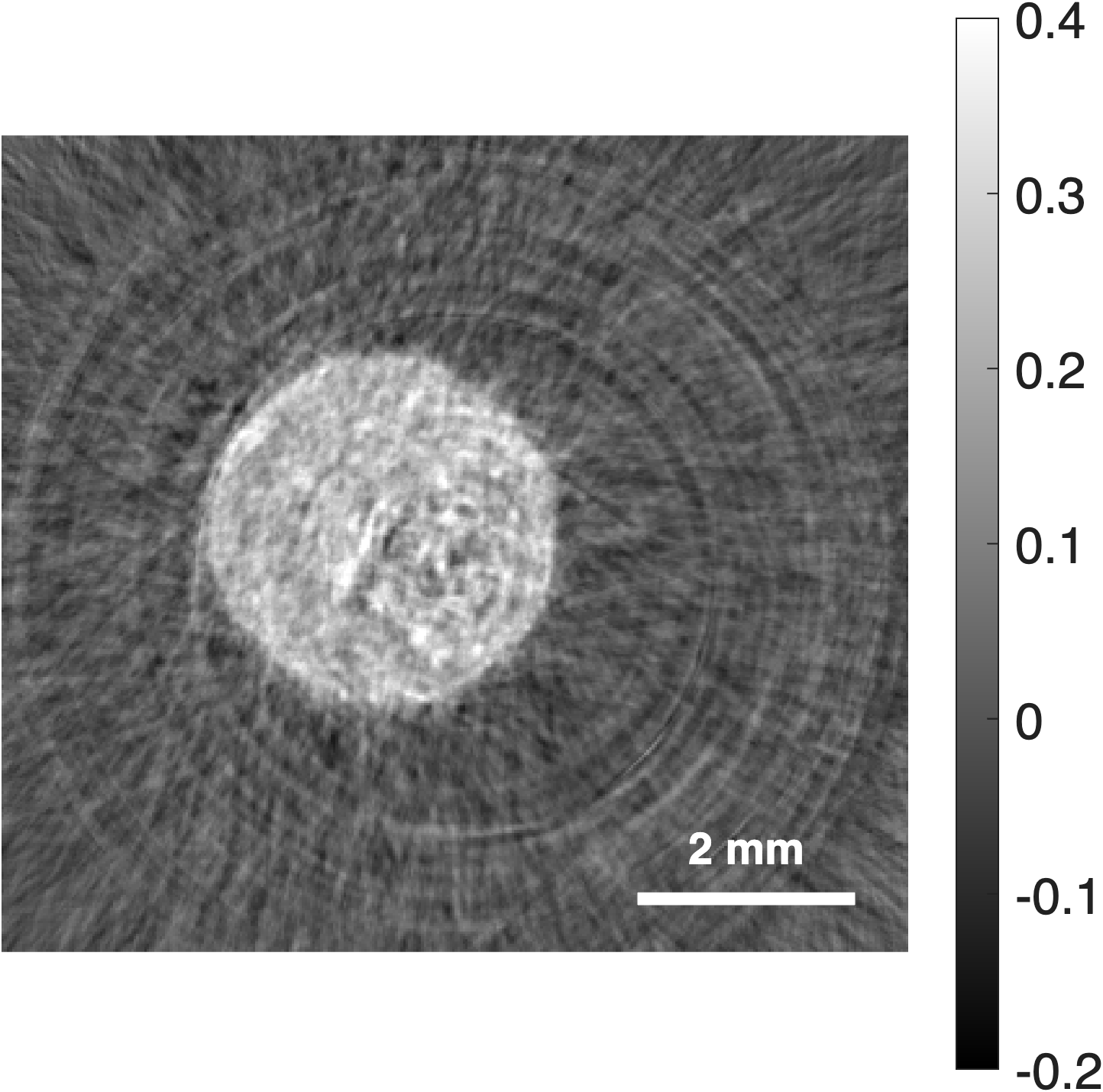}
    }%
    \hspace{0.008\textwidth}%
    \subcaptionbox{Coronal\label{fig:SS_S_coronal}}[0.23\textwidth]{%
        \scalebox{1}[1.0]{%
            \includegraphics[width=\linewidth]{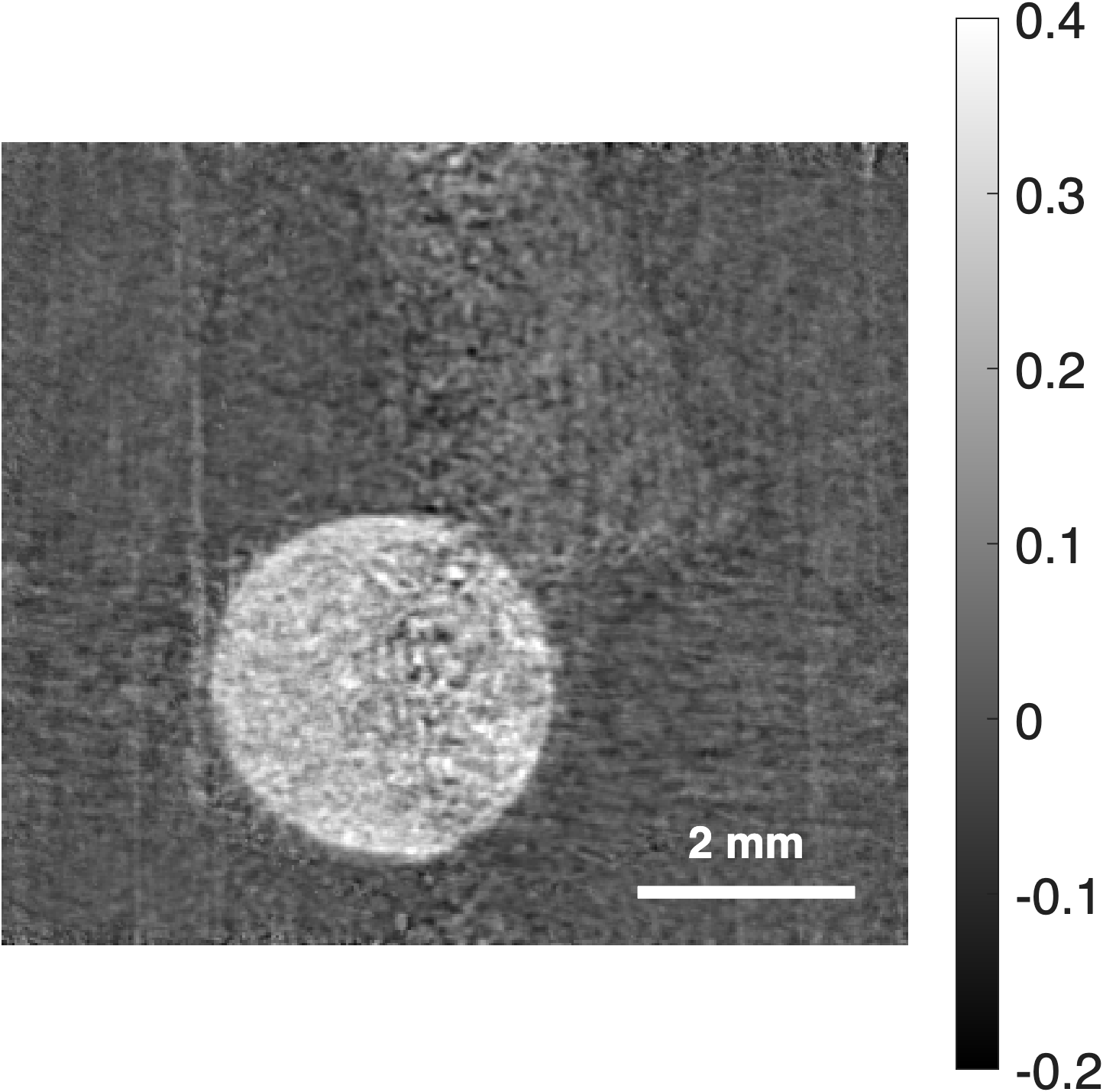}
        }
    }%

    \caption{Comparison of attenuation and dark-field CT
    reconstructions obtained using conventional phase stepping
    (PS) and single-shot iterative recovery (SS-IR).
    Axial and coronal cross-sectional images are presented
    for both reconstruction methods. All corresponding
    images are displayed using identical intensity ranges.
    Scale bars represent 2 mm.}

    \label{fig:CT_comparison}

\end{figure*}

The results of the CT for attenuation and dark-field are shown in Figure \ref{fig:CT_comparison}. Here PS(5$\times$5\,s) is compared with SS-IR recovery (1$\times$15\,s). The attenuation CT images obtained using SS-IR exhibit good visual agreement with those obtained using PS, with similar preservation of the object boundaries and internal structures. The dark-field CT images successfully reconstruct the scattering contrast of the porous alumina sphere, although ring artifacts are present in both PS and SS-IR reconstructions.  The present study primarily focuses on projection recovery, with a detailed quantitative characterization of CT image quality left for future work.

%%%%%%%%%%%%%%%%%%%%%%%%%%%%%%%%%%%
%CT results

%%%%%%%%%%%%%%%%%%%%%%%%%%%%%%%%%%%%

\section{Discussion}
\label{sec:discussion}
This study presents a single-shot iterative recovery (SS-IR) algorithm for recovering attenuation and dark-field signals from a single-exposure radiograph. The fully automated algorithm was applied to multiple projections for CT reconstructions.  Compared with the conventional Fourier-transform-based single-shot method, SS-IR provides improved image quality with fewer recovery artifacts while achieving results comparable to those obtained using phase stepping (PS). This leads to faster imaging times, with the potential of improved dose efficiency and mechanical stability. 

In Tables \ref{tab:image_metrics_attn} and \ref{tab:image_metrics_darkfield} the CNR for SS-IR at 15\,s is similar (attenuation) and higher (dark-field) than PS at 5$\times$5\,s (25\,s) for the porous sphere. This is promising, suggesting the possibility of dose reduction by eliminating phase stepping and modeling the reference and the object images. It is noted that the algorithm needs a certain SNR and that 1$\times$5\,s SS-IR (extracted as the first phase-step from the PS 5$\times$5\,s) was too noisy.

The motivation behind the choice of $F=c(x,y) \mu T_{\mathrm{est}}$ was that in a homogeneous region (with uniform attenuation coefficient $\mu$) the $\mu T_{\mathrm{est}}$ gives an estimate of the thickness along the x-ray path. The $c(x,y)$ will then adjust the region to region variation needed to suppress the stripes. The parameter $F_\mathrm{guess}$ is no longer used once $\mu T$ has been estimated. For the subsequent dark-field recovery of $S$, an initial value of $S = 0$ was sufficient, and the estimation was robust under the coarse-to-fine approach.

The performance of SS-IR is expected to improve with increased fringe visibility and signal-to-noise ratio (SNR), potentially achievable through the use of direct-conversion detectors. In future investigations we will examine the effects of fringe visibility, detector noise, and phase sensitivity on the performance of SS-IR for different imaging applications. 

In the current modulated phase grating (MPG) interferometry, fringes are directly resolved by the detector, allowing to image objects with relatively small pore sizes. We show porous objects that are visible for these  autocorrelation lengths (ACLs) as in our prior work \cite{bib:MeyerDeySciRep2024}; MPG configurations with larger ACLs (small-$W$ around  10 $\mu$m) and high visibility (0, $\pi$ modulated phase gratings), while maintaining resolvable fringes, could extend the applicability of this technique to lung imaging. The PMMA samples were included to create disparate regions in the images.

We considered multi-harmonics in our forward model (Eqs. \ref{eq:reference_signal} and \ref{eq:object_modeling}) as we did in our prior work with phase-stepping \cite{bib:Meyer2026moire}. However, applying multiple harmonics increased the number of parameters in an already ill-posed problem and appeared to overfit to noise. Hence we retained only the first harmonic in our model.

One limitation of the present MPG configuration is the relatively weak differential phase-contrast signal, which could not be reliably recovered, as indicated by the phase-stepping measurements (shown in the Appendix \ref{appendix:Phase}). Consequently, the proposed SS-IR algorithm does not recover the phase-contrast signal  and is currently limited to attenuation and dark-field imaging. Nevertheless, these two complementary imaging signals are particularly relevant for clinical applications such as pulmonary imaging, where dark-field contrast provides information about lung microstructure that is not accessible through conventional attenuation imaging. 

In this work, $c(x,y)$ is piecewise constant because the projections could be segmented into a small number of regions, even though structures overlap throughout the projections (the capsule wall overlaps the PMMA and the sphere everywhere, and the overlap is greatest in the lower part of the spherical object). Segmenting into smaller regions gave similar values of $c(x,y)$. The resulting regions may be smaller and more fragmented, but this is not expected to hurt the estimate of $c(x,y)$. Adjacent regions with similar values can be merged when needed. In clinical lung imaging, more advanced automatic segmentation may be needed to handle projections in which several tissues overlap (lungs and other tissue).

\section{Conclusion and Future Work}
\label{sec:conclusion}
In this study, we demonstrated single-shot iterative recovery (SS-IR) of attenuation and dark-field signals using an analyzer-less modulated phase grating (MPG) interferometer. The proposed method recovers both imaging signals from a single-exposure radiograph by modeling the measured reference and object intensities, eliminating the need for mechanical grating or sample stepping during signal retrieval. SS-IR was evaluated against conventional SS-FT and PS for radiographic imaging, and against PS for computed tomography (CT). The CT results are shown to demonstrate the feasibility of SS-IR on 230 projections and the tomographic capability of the MPG setup. CT volumes were reconstructed from both PS and SS-IR recovery, providing a first demonstration of tomography with an MPG interferometer.

Experimental results demonstrated that SS-IR produces attenuation and dark-field images with fewer reconstruction artifacts than SS-FT, while achieving results comparable to PS. These findings demonstrate the feasibility of iterative signal recovery from directly resolvable MPG fringes without the need for multiple phase-stepped exposures. The proposed approach has the potential to simplify x-ray interferometry acquisition and improve its suitability for applications requiring shorter acquisition times.
Future work will evaluate SS-IR using dedicated imaging phantoms and small-animal studies, and ultimate goal of translation to the clinic.

\section{Acknowledgments}
The authors gratefully acknowledge Dr. Kyungmin Ham and Professor L. G. Butler for their assistance in data acquisition. An earlier version of this work was presented at the 68th Annual Meeting $\&$ Exhibition of the American Association of Physicists in Medicine (AAPM$\vert$COMP 2026) \cite{bib:Taqi2026AAPM}. This research was supported in part by the Dr. Charles M. Smith Jr. Superior Graduate Student Scholarship in Medical Physics at the Louisiana State University-Mary Bird Perkins Cancer Center Medical Physics Program. 

\section{Author Contributions} 
MST designed and implemented the algorithms, constructed the phantom, conducted the radiograph and CT experiments, wrote the initial draft; HCM helped with initial CT acquisition protocols; JD guided and supervised all the aspects of the project. All authors contributed to the discussions and writing of the manuscript.
 
\section{Conflict of Interest}
JD is an inventor of two patents related to the Modulated Phase Grating Interferometry \cite{bib:MPGPatent1,bib:MPGPatent2}.

\newpage
\printbibliography

@manual{bib:MPGPatent1,
 title="{Phase Contrast X-ray Interferometry}",
 author={Dey, J. and Bhusal, N. and Butler, L. and Dowling, J. and Ham, K. and  Singh, V.},
 year={US Patent 10,872,708, Dec 22, 2020}
 }

@manual{bib:MPGPatent2,
 title="{Phase Contrast X-ray Interferometry}",
 author={Dey, J. and Bhusal, N. and Butler, L. and Dowling, J. and Ham, K. and  Singh, V.},
 year={US Patent 11,488,740 B2, Nov 1, 2022}
 }

@article{bib:BertilsonPMB2024,
author = {Bertilson, M. and von Hofsten O. and Maltz, J.S. and Herzen J. and Danielsson M.},
title = {{Analyzer-free hard x-ray interferometry}},
volume = {69},
journal = {Physics in Medicine and Biology},
number = {4},
publisher = {IOP Science},
pages = {045011},
year = {2024},
doi = {10.1088/1361-6560/ad1f84},
URL = {https://iopscience.iop.org/article/10.1088/1361-6560/ad1f84}
}

@article{bib:HidrovoMeyerRSI,
    author = {Hidrovo, I. and Dey, J. and Meyer, H. and Hussey, D. S. and Klimov, N. N. and Butler, L. G. and Ham, K. and Newhauser, W.},
    title = "{Neutron interferometry using a single modulated phase grating}",
    journal = {Review of Scientific Instruments},
    volume = {94},
    number = {4},
    pages = {045110},
    year = {2023},
    month = {04}
}

@ARTICLE{bib:MeyerDeySciRep2024,
  title    = "Theoretical and experimental analysis of the modulated phase
              grating X-ray interferometer",
  author   = "Meyer, Hunter and Dey, Joyoni and Carr, Sydney and Ham, Kyungmin
              and Butler, Leslie G and Dooley, Kerry M and Hidrovo, Ivan and
              Bleuel, Markus and Varga, Tamas and Schulz, Joachim and
              Beckenbach, Thomas and Kaiser, Konradin",
  journal  = "Scientific Reports",
  volume   =  14,
  number   =  1,
  pages    = "26780",
  month    =  nov,
  year     =  2024
}

@Article{bib:Marathe,
   Author="Marathe, S.  and Assoufid, L.  and Xiao, X.  and Ham, K.  and Johnson, W. W.  and Butler, L. G. ",
   Title="{{I}mproved algorithm for processing grating-based phase contrast interferometry image sets}",
   Journal="Rev Sci Instrum",
   Year="2014",
   Volume="85",
   Number="1",
   Pages="013704",
   Month="Jan"
}

@Article{bib:Bevins,
   Author="Bevins, N.  and Zambelli, J.  and Li, K.  and Qi, Z.  and Chen, G. H. ",
   Title="{{M}ulticontrast x-ray computed tomography imaging using {T}albot-{L}au interferometry without phase stepping}",
   Journal="Med Phys",
   Year="2012",
   Volume="39",
   Number="1",
   Pages="424--428",
   Month="Jan"
}

@article{bib:Meyer2026moire,
  title={Moir{\'e} artifact reduction in grating interferometry using multiple harmonics and total variation regularization},
  author={Meyer, Hunter C and Dey, Joyoni and Dooley, Conner B and Taqi, Murtuza S and Gala, Varun R and Morrison, Christopher D and Fontenot, Victoria L and Ham, Kyungmin and Butler, Leslie G and No{\"e}l, Alexandra},
  journal={Scientific Reports},
  year={2026},
  publisher={Nature Publishing Group UK, London}
}

@article{bib:cartier2016micrometer,
  title={Micrometer-resolution imaging using M{\"O}NCH: towards G2-less grating interferometry},
  author={Cartier, Sebastian and Kagias, Matias and Bergamaschi, Anna and Wang, Zhentian and Dinapoli, Roberto and Mozzanica, Aldo and Ramilli, Marco and Schmitt, Bernd and Br{\"u}ckner, Martin and Fr{\"o}jdh, Erik and others},
  journal={Synchrotron Radiation},
  volume={23},
  number={6},
  pages={1462--1473},
  year={2016},
  publisher={International Union of Crystallography}
}

@article{bib:teuffenbach2017grating,
  title={Grating-based phase-contrast and dark-field computed tomography: a single-shot method},
  author={Teuffenbach, Maximilian von and Koehler, Thomas and Fehringer, Andreas and Viermetz, Manuel and Brendel, Bernhard and Herzen, Julia and Proksa, Roland and Rummeny, Ernst J and Pfeiffer, Franz and No{\"e}l, Peter B},
  journal={Scientific reports},
  volume={7},
  number={1},
  pages={7476},
  year={2017},
  publisher={Nature Publishing Group UK London}
}

@article{bib:HaroldWen2010singleshot,
  title={Single-shot x-ray differential phase-contrast and diffraction imaging using two-dimensional transmission gratings},
  author={Wen, Harold H and Bennett, Eric E and Kopace, Rael and Stein, Ashley F and Pai, Vinay},
  journal={Optics letters},
  volume={35},
  number={12},
  pages={1932--1934},
  year={2010},
  publisher={Optical Society of America}
}

@article{bib:Jian_fu_Steppingfree,
  title={Fast x-ray differential phase contrast imaging with one exposure and without movements},
  author={Fu, Jian and Shi, Xianhong and Guo, Wei and Peng, Peng},
  journal={Scientific Reports},
  volume={9},
  number={1},
  pages={1113},
  year={2019},
  publisher={Nature Publishing Group UK London}
}

@article{bib:Ge2014Modified_grating,
  title={Grating based x-ray differential phase contrast imaging without mechanical phase stepping},
  author={Ge, Yongshuai and Li, Ke and Garrett, John and Chen, Guang-Hong},
  journal={Optics Express},
  volume={22},
  number={12},
  pages={14246--14252},
  year={2014},
  publisher={Optical Society of America}
}

@article{bib:Qian20072D_QuadratureDemod,
  title={Two-dimensional windowed Fourier transform for fringe pattern analysis: principles, applications and implementations},
  author={Kemao, Qian},
  journal={Optics and Lasers in Engineering},
  volume={45},
  number={2},
  pages={304--317},
  year={2007},
  publisher={Elsevier}
}

@article{bib:hahn2015statisticalCT,
  title={Statistical iterative reconstruction algorithm for X-ray phase-contrast CT},
  author={Hahn, Dieter and Thibault, Pierre and Fehringer, Andreas and Bech, Martin and Koehler, Thomas and Pfeiffer, Franz and No{\"e}l, Peter B},
  journal={Scientific reports},
  volume={5},
  number={1},
  pages={10452},
  year={2015},
  publisher={Nature Publishing Group UK London}
}

@article{bib:Urban2024DF_correction,
  title={Correction for X-ray scatter and detector crosstalk in dark-field radiography},
  author={Urban, Theresa and Noichl, Wolfgang and Engel, Klaus Juergen and Koehler, Thomas and Pfeiffer, Franz},
  journal={IEEE Transactions on Medical Imaging},
  volume={43},
  number={7},
  pages={2646--2656},
  year={2024},
  publisher={IEEE}
}

@article{bib:Spindler2025DPG,
  title={Synchrotron radiation based analyzer-free dual-phase dark-field lung imaging approach for radiography and CT},
  author={Spindler, Simon and Pereira, Alexandre and Organista, Caori and Zdora, Marie-Christine and Lovric, Goran and Lautizi, Ginevra and Dullin, Christian and Contillo, Adriano and Longo, Elena and Sodini, Nicola and others},
  journal={Scientific Reports},
  volume={15},
  number={1},
  pages={38615},
  year={2025},
  publisher={Nature Publishing Group UK, London}
}

@article{bib:Miao2015NanometricGratings,
  title={Enhancing tabletop x-ray phase contrast imaging with nano-fabrication},
  author={Miao, Houxun and Gomella, Andrew A and Harmon, Katherine J and Bennett, Eric E and Chedid, Nicholas and Znati, Sami and Panna, Alireza and Foster, Barbara A and Bhandarkar, Priya and Wen, Han},
  journal={Scientific reports},
  volume={5},
  number={1},
  pages={13581},
  year={2015},
  publisher={Nature Publishing Group UK, London}
}

@article{bib:Zanette2012trimodal,
  title={Trimodal low-dose X-ray tomography},
  author={Zanette, I and Bech, M and Rack, A and Le Duc, G and Tafforeau, P and David, C and Mohr, J and Pfeiffer, F and Weitkamp, T},
  journal={Proceedings of the National Academy of Sciences},
  volume={109},
  number={26},
  pages={10199--10204},
  year={2012},
  publisher={National Academy of Sciences}
}

@article{bib:kottler2007FringeScanning,
  title={Grating interferometer based scanning setup for hard x-ray phase contrast imaging},
  author={Kottler, C and Pfeiffer, F and Bunk, O and Gr{\"u}nzweig, C and David, C},
  journal={Review of Scientific Instruments},
  volume={78},
  number={4},
  year={2007},
  publisher={AIP Publishing}
}

@article{bib:Frank2022COVID_darfield,
  title={Dark-field chest X-ray imaging for the assessment of COVID-19-pneumonia},
  author={Frank, Manuela and Gassert, Florian T and Urban, Theresa and Willer, Konstantin and Noichl, Wolfgang and Schick, Rafael and Schultheiss, Manuel and Viermetz, Manuel and Gleich, Bernhard and De Marco, Fabio and others},
  journal={Communications Medicine},
  volume={2},
  number={1},
  pages={147},
  year={2022},
  publisher={Nature Publishing Group UK, London}
}

@article{bib:willer2021Clinical_DF,
  title={X-ray dark-field chest imaging for detection and quantification of emphysema in patients with chronic obstructive pulmonary disease: a diagnostic accuracy study},
  author={Willer, Konstantin and Fingerle, Alexander A and Noichl, Wolfgang and De Marco, Fabio and Frank, Manuela and Urban, Theresa and Schick, Rafael and Gustschin, Alex and Gleich, Bernhard and Herzen, Julia and others},
  journal={The Lancet Digital Health},
  volume={3},
  number={11},
  pages={e733--e744},
  year={2021},
  publisher={Elsevier}
}

@article{bib:ASTRA_vanAarle2016,
  author  = {van Aarle, Wim and Palenstijn, Willem Jan and Cant, Jeroen and Janssens, Eline and Bleichrodt, Folkert and Dabravolski, Andrei and De Beenhouwer, Jan and Batenburg, K. Joost and Sijbers, Jan},
  title   = {Fast and flexible {X}-ray tomography using the {ASTRA} toolbox},
  journal = {Optics Express},
  volume  = {24},
  number  = {22},
  pages   = {25129--25147},
  year    = {2016},
  doi     = {10.1364/OE.24.025129}
}

@article{bib:TOMOPY_Gursoy2014,
  author  = {G{\"u}rsoy, Doga and De Carlo, Francesco and Xiao, Xianghui and Jacobsen, Chris},
  title   = {{TomoPy}: a framework for the analysis of synchrotron tomographic data},
  journal = {Journal of Synchrotron Radiation},
  volume  = {21},
  number  = {5},
  pages   = {1188--1193},
  year    = {2014},
  doi     = {10.1107/S1600577514013939}
}

@inproceedings{bib:Taqi2026AAPM,
  author       = {Murtuza Taqi and Joyoni Dey and Hunter Meyer},
  title        = {Single-Shot Iterative Reconstruction of X-Ray Grating Interferometry },
  booktitle    = {68th Annual Meeting \& Exhibition of the American Association of Physicists in Medicine (AAPM|COMP 2026)},
  year         = {2026},
  address      = {Vancouver, Canada},
  month        = {July},
  note         = {Snap Oral Presentation in the session Diagnostic and      Interventional Radiology Physics SNAP Oral: Emerging Imaging Technologies
     },
    url          = {https://studio.m-anage.com/aapm/2026am/meetingapp.cgi/Paper/25231}
}

@article{bib:Tang2023BeamHardening,
  title={Pixel-wise beam-hardening correction for dark-field signal in X-ray dual-phase grating interferometry},
  author={Tang, Ruizhi and Organista, Caori and Romano, Lucia and Van Hoorebeke, Luc and Stampanoni, Marco and Aelterman, Jan and Boone, Matthieu N},
  journal={Optics Express},
  volume={31},
  number={24},
  pages={40450--40468},
  year={2023},
  publisher={Optica Publishing Group}
}

@article{bib:Scherer2015kidney,
  author  = {Scherer, Kai and Braig, Eva and Willer, Konstantin and Willner, Marian and Fingerle, Alexander A. and Chabior, Michael and Herzen, Julia and Eiber, Matthias and Haller, Bernhard and Straub, Melanie and Schneider, Hanns and Rummeny, Ernst J. and Noël, Peter B. and Pfeiffer, Franz},
  title   = {Non-invasive differentiation of kidney stone types using {X}-ray dark-field radiography},
  journal = {Scientific Reports},
  volume  = {5},
  pages   = {9527},
  year    = {2015},
  doi     = {10.1038/srep09527}
}

@article{bib:yoshioka2020cartilage,
  title={Imaging evaluation of the cartilage in rheumatoid arthritis patients with an x-ray phase imaging apparatus based on Talbot-Lau interferometry},
  author={Yoshioka, Hiroyuki and Kadono, Yuho and Kim, Yoon Taek and Oda, Hiromi and Maruyama, Takashi and Akiyama, Yuji and Mimura, Toshihide and Tanaka, Junji and Niitsu, Mamoru and Hoshino, Yoshihide and others},
  journal={Scientific Reports},
  volume={10},
  number={1},
  pages={6561},
  year={2020},
  publisher={Nature Publishing Group UK, London}
}

\appendix
%\section{Phase Recovery}
%\label{appendix:Phase}
%This following figures shows the recovery of attenuation, differential-phase and dark-field using the Phase stepping method. 

\renewcommand{\thefigure}{A.\arabic{figure}}
\setcounter{figure}{0}

\section{Phase Recovery}
\label{appendix:Phase}
The following figure shows the recovery of attenuation, differential-phase and dark-field using the Phase stepping method with the same acquisition and experimental setup(Day B) as defined in section \ref{sec:Experimental}.

\begin{figure}[htbp]
    \centering

    % Top row: Three figures
    \begin{subfigure}[t]{0.32\linewidth}
        \centering
        \includegraphics[width=\linewidth]{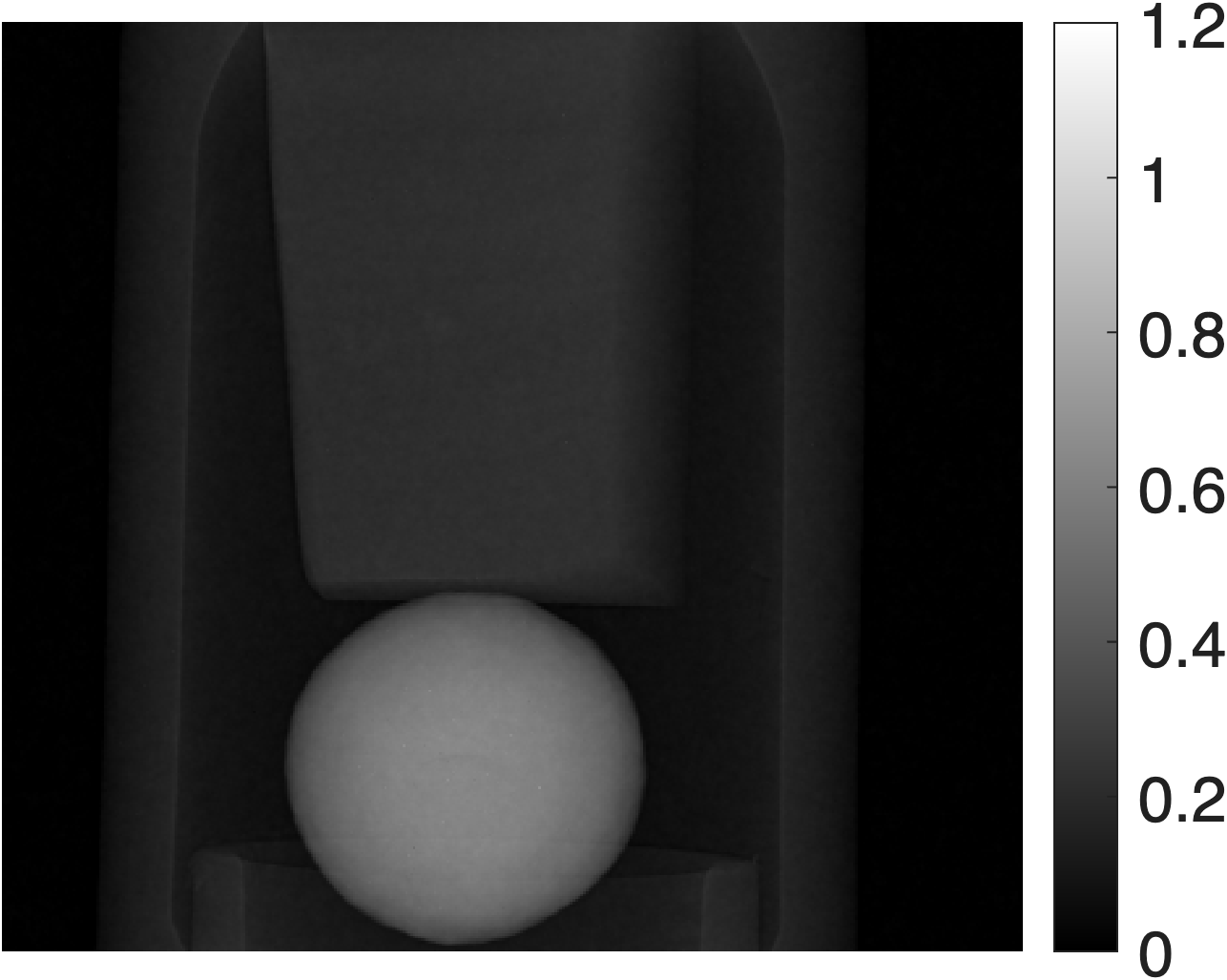}
        \caption{Attenuation image.}
        \label{fig:1a muT}
    \end{subfigure}
    \hfill
    \begin{subfigure}[t]{0.32\linewidth}
        \centering
        \includegraphics[width=\linewidth]{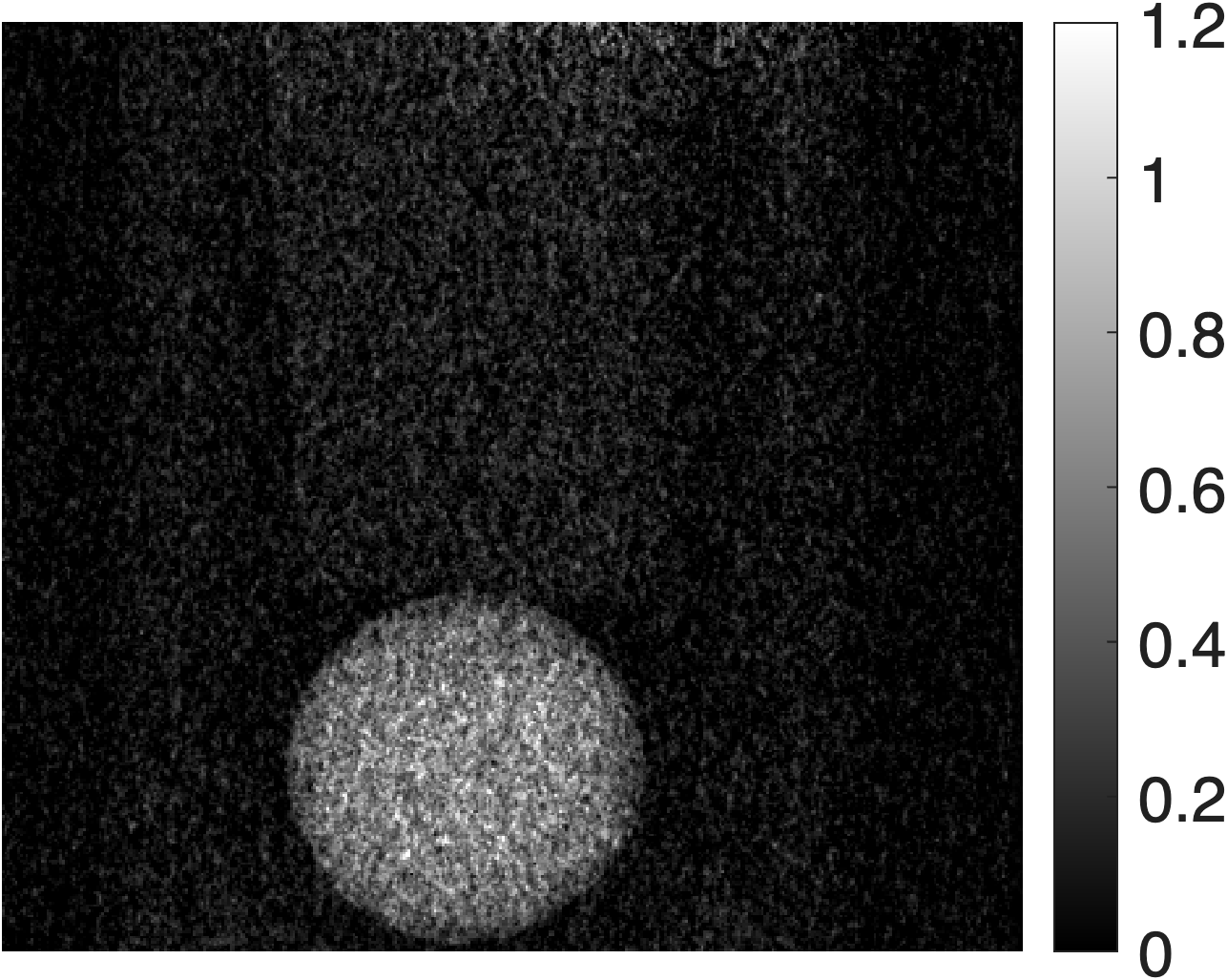}
        \caption{Dark-field image.}
        \label{fig:1b S}
    \end{subfigure}
    \hfill
    \begin{subfigure}[t]{0.32\linewidth}
        \centering
        \includegraphics[width=\linewidth]{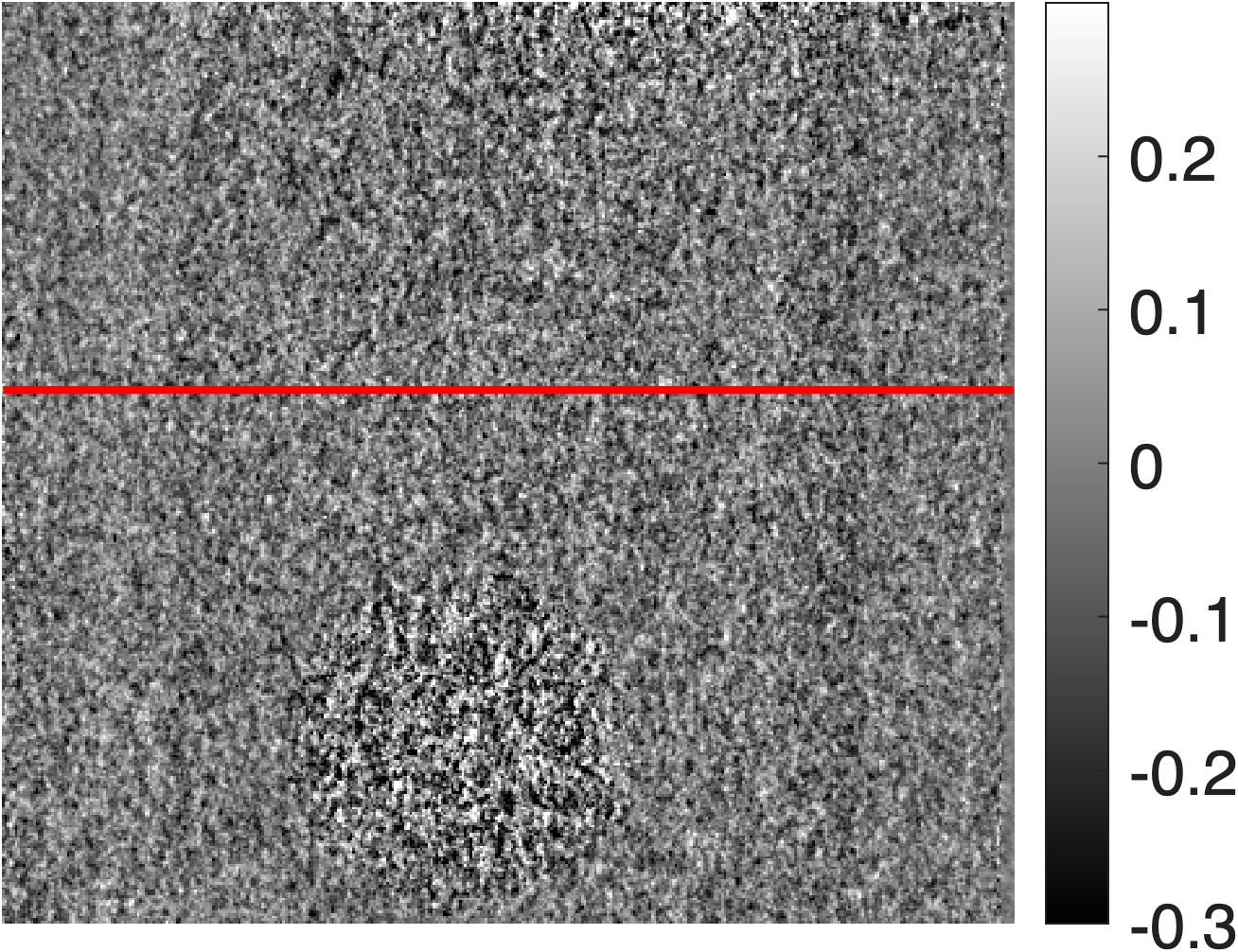}
        \caption{Differential-phase contrast image.}
        \label{fig:1c DPC}
    \end{subfigure}

    \par\vspace{0.3cm}

    % Bottom row: One full-width figure
    \begin{subfigure}[t]{\linewidth}
        \centering
        \includegraphics[width=\linewidth]{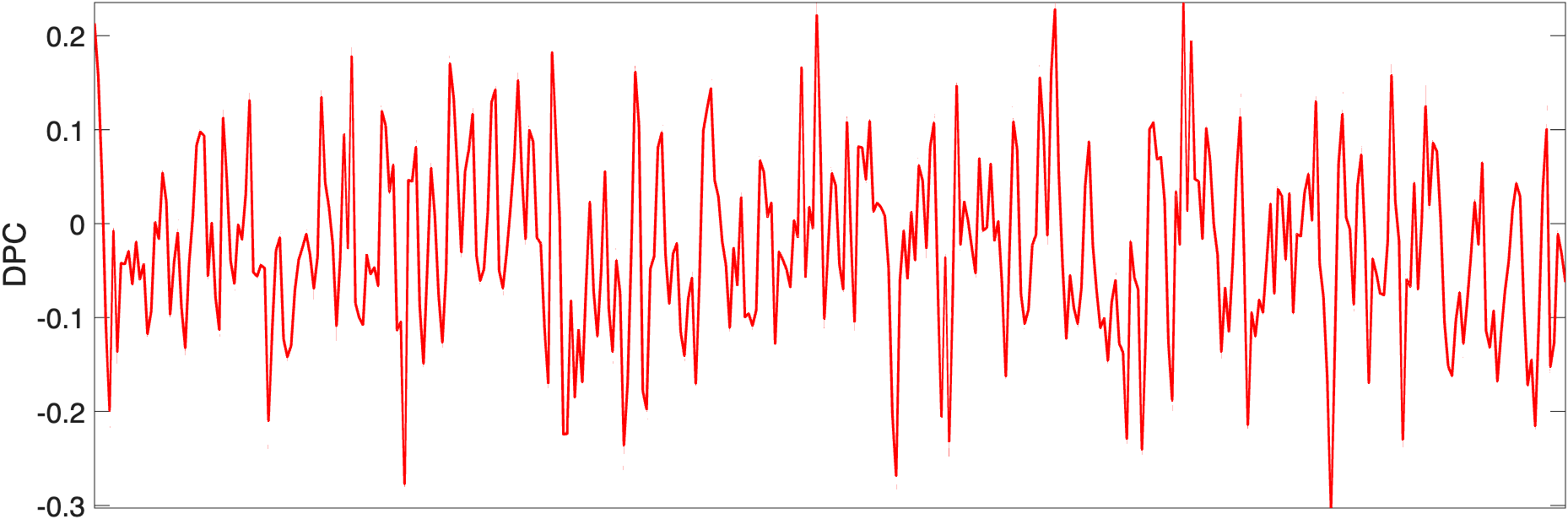}
        \caption{}
        \label{fig:1d DPC lineProfile}
    \end{subfigure}

    \caption{Phase stepped recovery (5 steps of 5\,s each) of $\mu T$, $S$ and differential-phase contrast(rad) along with the line profile of differential-phase contrast(rad).}
    \label{fig:combined}
\end{figure}

\renewcommand{\thefigure}{B.\arabic{figure}}
\setcounter{figure}{0}

\section{C-mask}
\label{Appendix B}
\begin{figure}[htbp]
    \centering
    \includegraphics[width=0.45\linewidth]{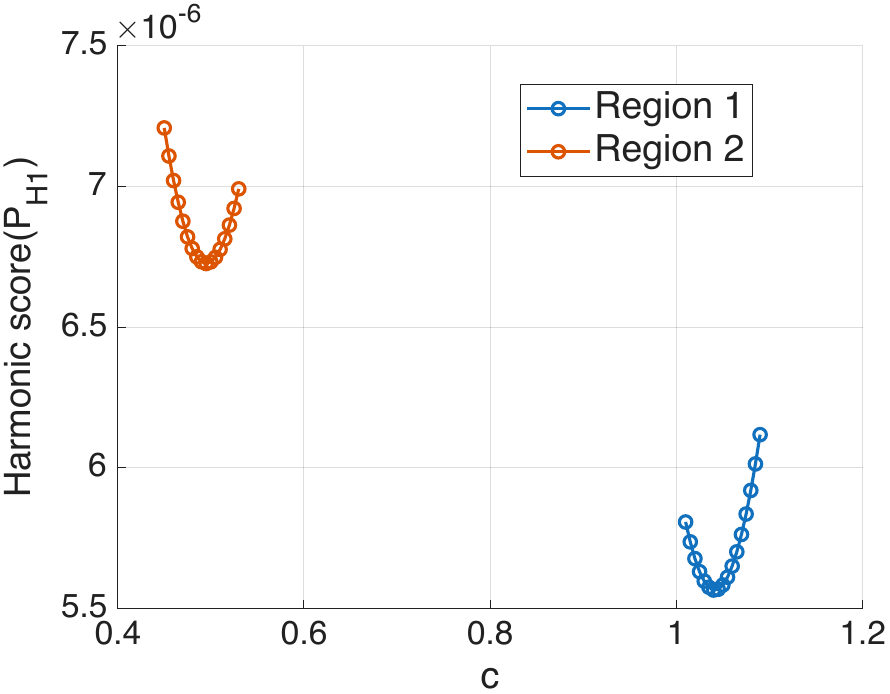}
    \caption{Residual first-harmonic score ($P_{H1}$) versus 
    coefficient $c$ for two segmented regions from Fig. \ref{fig:c_mask_b}. }
    \label{fig:Ph1_vs_c}
\end{figure}

Figure~\ref{fig:Ph1_vs_c} shows $P_{H1}$ as a function of $c$ for different regions of the image. The parameter $c$ was searched over the interval [0.2, 1.5] in steps of 0.1, followed by a finer search around the minimum of $P_{H1}$. 
The region 1 is the spherical region from the Figure \ref{fig:c_mask_b} and region 2 is the rest of the region. 

\end{document}